\documentclass[a4paper, 11pt]{article}
\pdfoutput=1

\usepackage{jheppub}
\usepackage[utf8]{inputenc}
\usepackage[T1]{fontenc}
\usepackage{afterpage}
\usepackage{multirow}
\usepackage{rotating}
\usepackage{bm}

\newcommand{\Dmq}{\Delta m^2}
\newcommand{\dCP}{\delta_\text{CP}}
\newcommand{\Nuc}[2]{{\ensuremath{\mbox{}^{#1}}\text{#2}}}
\newcommand{\eVq}{\ensuremath{\text{eV}^2}}

\renewcommand{\Im}{\mathop{\mathrm{Im}}}
\newcommand{\diag}{\mathop{\mathrm{diag}}}
\newcommand{\SumNu}{{\textstyle\sum} m_\nu}
\newcommand{\IOmNO}{\text{IO\(-\)NO}}

\newcommand{\NEW}{$\Rightarrow$}

\newcommand{\PGst}{\text{PG$^*$}}
\newcommand{\PGpl}{\text{PG$^+$}}

\newcommand{\LRT}{\text{PG$^\textsc{lr}$}}
\newcommand{\cPGst}{\tilde\chi^2_\PGst}
\newcommand{\cPGpl}{\tilde\chi^2_\PGpl}

\newcommand{\cLRT}{\chi^2_\textsc{lr}}

\newenvironment{pagefigure}{\begin{figure}[!p]}{\afterpage\clearpage\end{figure}}

\makeatletter
\DeclareRobustCommand\recite[1]{\begingroup\@fileswfalse\cite{#1}\endgroup}
\makeatother

\graphicspath{{Figures/}}

\allowdisplaybreaks

\title{NuFit~7.0: global analysis of three-flavor neutrino
  oscillations: robustness or fragility of the mass ordering
  determination}

\author[a,b]{Ivan Esteban,}
\affiliation[a]{Department of Physics, University of the Basque
  Country UPV/EHU, PO Box 644, 48080 Bilbao, Spain}
\affiliation[b]{EHU Quantum Center, University of the Basque Country
  UPV/EHU, PO Box 644, 48080 Bilbao, Spain}
\emailAdd{ivan.esteban@ehu.eus}

\author[c,d,e]{M.~C.~Gonzalez-Garcia,}
\affiliation[c]{Departament de F\'{\i}sica Qu\`antica i
  Astrof\'{\i}sica and Institut de Ciencies del Cosmos, Universitat de
  Barcelona, Diagonal 647, E-08028 Barcelona, Spain}
\affiliation[d]{Instituci\'o Catalana de Recerca i Estudis
  Avan\c{c}ats (ICREA), Pg.\ Lluis Companys 23, 08010 Barcelona,
  Spain.}
\affiliation[e]{C.N.~Yang Institute for Theoretical Physics, State
  University of New York at Stony Brook, Stony Brook, NY 11794-3840,
  USA}
\emailAdd{concha.gonzalez-garcia@stonybrook.edu}

\author[f]{Michele Maltoni,}
\affiliation[f]{Instituto de F\'{\i}sica Te\'orica UAM/CSIC, Calle de
  Nicol\'as Cabrera 13--15, Universidad Aut\'onoma de Madrid,
  Cantoblanco, E-28049 Madrid, Spain}
\emailAdd{michele.maltoni@csic.es}

\author[g]{Ivan Martinez-Soler,}
\affiliation[g]{Departamento de F\'isica Te\'orica, Universidad Aut\'onoma
  de Madrid, Cantoblanco, 28049, Madrid, Spain}
\emailAdd{ivan.martinez@uam.es}

\author[h,i]{Jo\~ao Paulo Pinheiro,}
\affiliation[h]{State Key Laboratory of Dark Matter Physics, Tsung-Dao
  Lee Institute \& School of Physics and Astronomy, Shanghai Jiao Tong
  University, China}
\affiliation[i]{Key Laboratory for Particle Astrophysics and Cosmology
  (MOE) \& Shanghai Key Laboratory for Particle Physics and Cosmology,
  Shanghai Jiao Tong University, Shanghai 200240, China}
\emailAdd{joaopaulo.pinheiro@sjtu.edu.cn}

\author[j]{Thomas Schwetz}
\affiliation[j]{Institut f\"ur Astroteilchenphysik, Karlsruher
  Institut für Technologie (KIT), 76021 Karlsruhe, Germany}
\emailAdd{schwetz@kit.edu}

\abstract{We present an updated global analysis of neutrino
  oscillation data as of December 2026.  We provide updated ranges for
  all oscillation parameters, featuring percent-level precision on
  $\theta_{12}$, $\theta_{13}$, $\Dmq_{21}$, and $|\Dmq_{3\ell}|$.  We
  then focus on the robustness of the emerging preference for the
  normal mass ordering.  In the global analysis, this tendency is
  driven mostly by atmospheric neutrino data in combination with the
  JUNO reactor experiment.  Quantitatively, we find that the best-fit
  point in normal ordering is favored with respect to that in inverted
  ordering by $\Delta\chi^2 = 2.1$, $5.0$, $14.2$ for fits without
  atmospheric data, with our own analysis of IceCube atmospheric
  results, and adding the $\chi^2$ tables for atmospheric data
  provided by IceCube, Super-Kamiokande and ORCA, respectively.  We
  discuss in detail how these preferences emerge, the contribution of
  the various experiments, and the caveats and fragility of these
  results.  We also study the consistency of different data sets with
  respect to the results of the global analysis and identify the two
  most severe tensions, both above $3\sigma$: Super-Kamiokande reactor
  data in the determination of $\Dmq_{21}$, and ORCA atmospheric data
  in the determination of $|\Dmq_{3\ell}|$, the latter with a
  potential impact on the mass ordering determination.}

\preprint{IFT-UAM/CSIC-197, YITP-SB-2024-XXX}


\begin{document}

\maketitle

\section{Introduction}

For more than two decades, the comprehensive analysis of the neutrino
oscillation data performed by phenomenological
groups~\cite{Esteban:2024eli, Capozzi:2025ovi, Beccaria:2026uzw} has
been our main tool to determine the flavour structure of the leptonic
sector.  Till very recently, the results of these analyses could be
cleanly classified in two categories: on the one hand, dominant
two-neutrino oscillation effects; on the other hand, three-neutrino
phenomena that were subdominant or quantitatively small in individual
experiments.  In the last years, the results of the different
phenomenological groups have been in very good quantitative agreement
on the dominant aspects: (i) that mass-driven oscillations between
three neutrino states of different mass and three different mixing
angles account for the vast majority of the results, (ii) the
determined ranges of absolute values of the two independent mass
differences and the three mixing angles, (iii) and that when
redundant, the results from different experiments on the dominant
quantities in this picture are statistically compatible.  The
subdominant three-neutrino oscillation effects in the analyzed
experiments were the mass ordering (MO) of the three states, the
possible maximality of one of the mixing angles ($\theta_{23}$ in the
standard parametrization), and the amount of leptonic CP violation.
For those, reasonable agreement was also found among the different
phenomenological analyses within the relatively poor precision with
which they are determined.

This neat classification between dominant and subdominant effects is
starting to be challenged by results from the Jiangmen Underground
Neutrino Observatory (JUNO).  This experiment is designed for
precision measurements of $\Dmq_{21}$, $\theta_{12}$, and
$\Dmq_{31}$~\cite{JUNO:2022mxj}, and for single-handedly determining
the neutrino mass ordering with more than $3\sigma$
significance~\cite{JUNO:2015zny} via the subtle interference effect
between fast ($\Dmq_{31}$-driven) and slow ($\Dmq_{21}$-driven)
oscillation modes~\cite{Petcov:2001sy, Choubey:2003qx}.  Though JUNO
is still far from this second goal, already with their first
results~\cite{JUNO:2025gmd}, obtained with 59.1 days of exposure, they
reached world-leading precision on their dominant oscillation
parameters, $\Dmq_{21}$ and $\theta_{12}$.  In addition, with the
result obtained with 207.2 days, they have provided leading precision
on the mass splitting $\Dmq_{31}$ once the value compatible with the
rest of the experiments is selected.

The JUNO results potentially permit a much earlier identification of
the MO from the combination of independent percent-level
determinations of $|\Dmq_{31}|$ from JUNO and $\nu_\mu/\bar{\nu}_\mu$
disappearance data, as mentioned in Refs.~\cite{Choubey:2003qx,
  deGouvea:2005hk} and demonstrated in detail in
Ref.~\cite{Nunokawa:2005nx} (see also~\cite{Minakata:2006gq,
  Blennow:2013vta, Cabrera:2020ksc, Parke:2024xre, Machado:2026shm}).
However, in this context, it is important to remark that the current
percent-level determinations of $|\Dmq_{31}|$ from
$\nu_\mu/\bar{\nu}_\mu$ disappearance data ---required for the
significant determination of the MO from this effect--- emerge from
combining results from several experiments performed with accelerator
neutrinos at long baselines (LBL) as well as with atmospheric
neutrinos.  This brings an intrinsic dependence of the MO
determination on the details of such combinations.

It is with this observation in mind that in this work we present the
latest analysis within the NuFIT program, NuFIT~7.0.  The main updates
with respect to our latest published results~\cite{Esteban:2024eli}
are as follows.  In the reactor sector, we include spectral data from
the 207.2-day results of JUNO~\cite{JUNO:2026tap}, from the 1.46
kiloton-year exposure of both Datasets I \& II of
SNO+~\cite{SNO:2025chx}, from the first observation of reactor
neutrinos at long baselines in
Super-Kamiokande~\cite{Super-Kamiokande:2026rrv}, and from the
far-detector/near-detector results of the full 3800-day dataset of
RENO~\cite{RENO:2025wbu}.  On the methodology front, we have updated
our analysis of the Daya Bay reactor antineutrino spectrum with the
details provided by the collaboration in their full data
release~\cite{DayaBay:2025zenodo}.  Furthermore, the reactor
antineutrino fluxes provided by Daya Bay ~\cite{DayaBay:2021dqj} are
now consistently employed in our analysis of all reactor data with the
only exception of the analysis of Super-Kamiokande reactor data (see
Sec.~\ref{sec:12}).  Regarding LBL experiments, we have updated our
analysis of T2K to include the improvements in systematics and flux
modelling presented at Neutrino 2026~\cite{T2K:nu26}, and we have
extended and improved our MINOS/MINOS+ analysis as described in detail
in Appendix~\ref{sec:MINOS}.  For atmospheric neutrinos, we include
our own new analysis of the eight years of IceCube/DeepCore
data~\cite{IceCubeCollaboration:2023wtb}.  We also include the latest
$\chi^2$ maps provided by the collaborations of their analysis of
atmospheric neutrino samples: 9.3 years of IceCube/DeepCore
data~\cite{IceCube:2024xjj,IC:data2024}, and 1.4 Mton-year of
KM3NeT/ORCA data~\cite{deJongNeutrino2026}.

The outline of the paper is as follows.  In Sec.~\ref{sec:global26} we
present the results of our updated global analysis by providing the
best fit, allowed ranges, and 2-dimensional confidence regions for all
oscillation parameters; as well as the allowed absolute values of the
mixing-matrix elements and the leptonic Jarlskog invariant.
Section~\ref{sec:12} contains the details of the improvements in the
``12'' sector, and the status of the compatibility between the result
from solar and reactor experiments.  In Sec.~\ref{sec:cpt23} we
present the status of the mixing parameters $\theta_{13}$,
$\theta_{23}$ and the CP violating phase $\dCP$.  Sec.~\ref{sec:mo}
focuses on the determination of the MO.  We carefully evaluate the
contribution of and dependence on: (i) $\nu_e$ appearance at
accelerator experiments (Sec.~\ref{sec:lblap}) ---including the
current status of the compatibility between T2K and NOvA data---, (ii)
the complementarity of the $\Dmq_{3\ell}$ determination from
$\nu_\mu/\bar{\nu}_\mu$ disappearance in accelerators and $\bar\nu_e$
disappearance at reactors (Sec.~\ref{sec:reaclbl}) after the latest
JUNO results, and (iii) atmospheric neutrino results
(Sec.~\ref{sec:atm}).  The global status of the MO determination is
summarized in Sec.~\ref{sec:mo-summary}.  In Sec.~\ref{sec:absmass} we
provide the relevant ranges and correlations between absolute neutrino
mass observables.  We summarize our results in
Section~\ref{sec:conclu}.  A list of all the used data is provided in
the Appendix~\ref{sec:appendix-data26}.  In Appendix~\ref{sec:MINOS}
we provide details on our analysis of MINOS/MINOS+ data,
Appendix~\ref{sec:PG} offers additional consistency studies of
accelerator data as well as the global fit, and in
Appendix~\ref{sec:T_acc} we provide an analytical derivation of the
mass ordering test statistic distribution for the reactor--accelerator
disappearance synergy.

\section{Global analysis}
\label{sec:global26}
\begin{table}[t]\centering
  \begin{tabular}{l|l}
    Label & Experiments included
    \\
    \hline\hline
    Solar & All experiments listed under Solar in Appendix~\ref{sec:appendix-data26}
    \\
    React-LBL & KamLAND, Super-Kamiokande reactor ($\equiv$ SK-reactor),
    \\[-0.5mm]
    & and SNO+ reactor ($\equiv$ SNO+ reactor)
    \\
    Solar + RLBL+J & Solar, React-LBL, and JUNO (marginalized over $\Dmq_{3\ell}$)
    \\
    \hline
    React-MBL & Double-Chooz, RENO, and Daya Bay
    \\
    RMBL+J
    & React-MBL and JUNO (with fixed $\theta_{12}$,$\Dmq_{21}$)
    \\
    \hline
    Accel-APP & $\nu_e$\&$\bar\nu_e$ appearance data in MINOS, T2K, and NOvA
    \\
    Accel-DIS & $\nu_\mu$\&$\bar\nu_\mu$ disappearance data in MINOS, T2K, and NOvA
    \\
    Accel  & Both APP and DIS data in MINOS, T2K, and NOvA
    \\
    \hline
    R+MINOS(-DIS)&  RMBL+J and MINOS(-DIS)
    \\
    \multicolumn{2}{c}{equivalently R+T2K(-DIS), R+NOvA(-DIS), or R+Accel(-DIS)}
    \\
    \hline
    Atmos
    & IC23 for analysis with ATM-IC23
    \\
    Atmos or $\equiv$ ATM-tbl &
    IC24, SK-atmos, and ORCA for analysis with ATM-tables
    \\
    \hline
    R+IC23 & RMBL+J and IC23
    \\
    \multicolumn{2}{c}{equivalently R+IC24,R+SK-atmos, R+ORCA, R+ATM-tbl}
    \\
    \hline
  \end{tabular}
  \caption{Labels for different data sets and assumptions in our analysis.}
  \label{tab:abbrevs}
\end{table}

\begin{table}[t]\centering\footnotesize
  \catcode`?=\active\def?{\hphantom{0}}
  \begin{tabular}{c|l|cc|cc}
    \hline\hline
    \multirow{11}{*}{\begin{sideways}\hspace*{-6.5em} with ATM-IC23\end{sideways}} &
    & \multicolumn{2}{c|}{Normal Ordering (best fit)}
    & \multicolumn{2}{c}{Inverted Ordering ($\Delta\chi^2 = 5.0$)}
    \\
    \cline{3-6}
    && bfp $\pm 1\sigma$ & $3\sigma$ range
    & bfp $\pm 1\sigma$ & $3\sigma$ range
    \\
    \cline{2-6}
    \rule{0pt}{4mm}\ignorespaces
    & $\sin^2\theta_{12}$
    & $0.3039_{-0.0055}^{+0.0054}$ & $0.2875 \to 0.3212$
    & $0.3034_{-0.0054}^{+0.0057}$ & $0.2872 \to 0.3208$
    \\[1mm]
    & $\theta_{12}/^\circ$
    & $33.46_{-0.35}^{+0.34}$ & $32.43 \to 34.52$
    & $33.42_{-0.34}^{+0.35}$ & $32.40 \to 34.50$
    \\[3mm]
    & $\sin^2\theta_{23}$
    & $0.480_{-0.015}^{+0.076}$ & $0.441 \to 0.581$
    & $0.553_{-0.015}^{+0.013}$ & $0.443 \to 0.587$
    \\[1mm]
    & $\theta_{23}/^\circ$
    & $43.86_{-0.88}^{+4.35}$ & $41.60 \to 49.67$
    & $48.02_{-0.89}^{+0.73}$ & $41.75 \to 50.00$
    \\[3mm]
    & $\sin^2\theta_{13}$
    & $0.02240_{-0.00057}^{+0.00052}$ & $0.02069 \to 0.02400$
    & $0.02245_{-0.00052}^{+0.00053}$ & $0.02086 \to 0.02405$
    \\[1mm]
    & $\theta_{13}/^\circ$
    & $8.61_{-0.11}^{+0.10}$ & $8.27 \to 8.91$
    & $8.62_{-0.10}^{+0.10}$ & $8.31 \to 8.92$
    \\[3mm]
    & $\dCP/^\circ$
    & $207_{-38}^{+24}$ & $117 \to 406$
    & $287_{-26}^{+22}$ & $209 \to 346$
    \\[3mm]
    & $\dfrac{\Dmq_{21}}{10^{-5}~\eVq}$
    & $7.451_{-0.069}^{+0.071}$ & $7.241 \to 7.662$
    & $7.438_{-0.067}^{+0.072}$ & $7.229 \to 7.653$
    \\[3mm]
    & $\dfrac{\Dmq_{3\ell}}{10^{-3}~\eVq}$
    & $+2.514_{-0.015}^{+0.015}$ & $+2.469 \to +2.563$
    & $-2.526_{-0.017}^{+0.018}$ & $-2.574 \to -2.462$
    \\[2mm]
    \hline\hline
    \multirow{11}*{\begin{sideways}\hspace*{-6.5em}with ATM-tables\end{sideways}} &
    & \multicolumn{2}{c|}{Normal Ordering (best fit)}
    & \multicolumn{2}{c}{Inverted Ordering ($\Delta\chi^2 = 14.2$)}
    \\
    \cline{3-6}
    && bfp $\pm 1\sigma$ & $3\sigma$ range
    & bfp $\pm 1\sigma$ & $3\sigma$ range
    \\
    \cline{2-6}
    \rule{0pt}{4mm}\ignorespaces
    & $\sin^2\theta_{12}$
    & $0.3038_{-0.0056}^{+0.0054}$ & $0.2874 \to 0.3210$
    & $0.3034_{-0.0055}^{+0.0057}$ & $0.2871 \to 0.3208$
    \\[1mm]
    & $\theta_{12}/^\circ$
    & $33.45_{-0.35}^{+0.34}$ & $32.42 \to 34.51$
    & $33.42_{-0.34}^{+0.35}$ & $32.40 \to 34.50$
    \\[3mm]
    & $\sin^2\theta_{23}$
    & $0.480_{-0.015}^{+0.025}$ & $0.442 \to 0.579$
    & $0.548_{-0.016}^{+0.012}$ & $0.446 \to 0.581$
    \\[1mm]
    & $\theta_{23}/^\circ$
    & $43.83_{-0.84}^{+1.46}$ & $41.68 \to 49.55$
    & $47.77_{-0.90}^{+0.71}$ & $41.91 \to 49.66$
    \\[3mm]
    & $\sin^2\theta_{13}$
    & $0.02237_{-0.00060}^{+0.00052}$ & $0.02065 \to 0.02398$
    & $0.02244_{-0.00052}^{+0.00053}$ & $0.02086 \to 0.02405$
    \\[1mm]
    & $\theta_{13}/^\circ$
    & $8.60_{-0.12}^{+0.10}$ & $8.26 \to 8.91$
    & $8.62_{-0.10}^{+0.10}$ & $8.30 \to 8.92$
    \\[3mm]
    & $\dCP/^\circ$
    & $211_{-39}^{+27}$ & $128 \to 366$
    & $277_{-23}^{+21}$ & $207 \to 335$
    \\[3mm]
    & $\dfrac{\Dmq_{21}}{10^{-5}~\eVq}$
    & $7.449_{-0.068}^{+0.072}$ & $7.239 \to 7.662$
    & $7.437_{-0.067}^{+0.074}$ & $7.227 \to 7.653$
    \\[3mm]
    & $\dfrac{\Dmq_{3\ell}}{10^{-3}~\eVq}$
    & $+2.506_{-0.014}^{+0.014}$ & $+2.462 \to +2.551$
    & $-2.505_{-0.018}^{+0.022}$ & $-2.555 \to -2.435$
    \\[2mm]
    \hline\hline
  \end{tabular}
  \caption{Three-flavor oscillation parameters from our fit to global
    data for the two variants of the analysis described in the text.
    The numbers in the 1st (2nd) column are obtained assuming NO (IO),
    \textit{i.e.}, relative to the respective local minimum.  Note
    that $\Dmq_{3\ell} \equiv \Dmq_{31} > 0$ for NO and $\Dmq_{3\ell}
    \equiv \Dmq_{32} < 0$ for IO.}
  \label{tab:bfranges26}
\end{table}

\begin{pagefigure}\centering
  \includegraphics[width=0.86\textwidth]{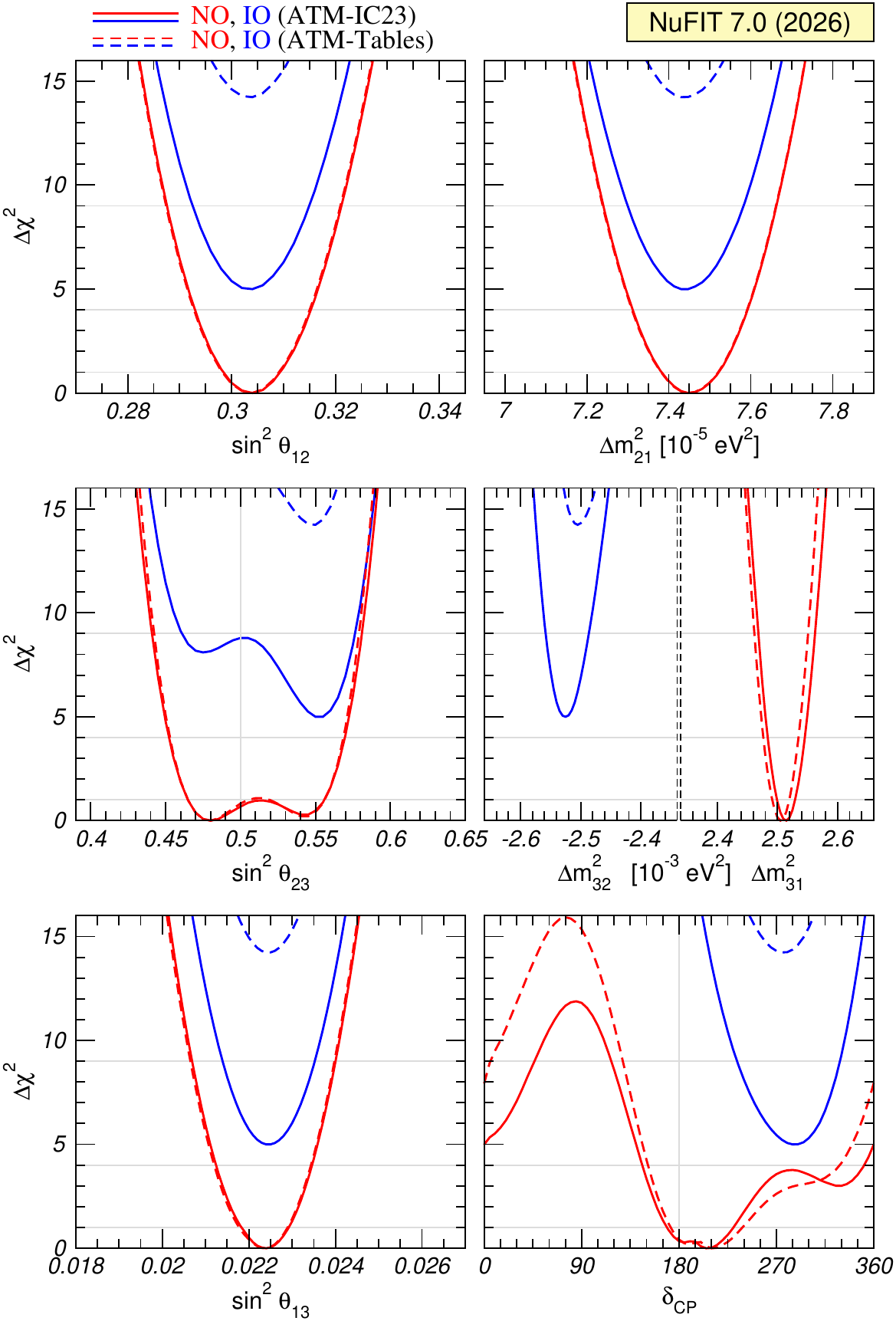}
  \caption{Global $3\nu$ oscillation analysis.  We show $\Delta\chi^2$
    profiles minimized with respect to all undisplayed parameters.
    The red (blue) curves correspond to Normal (Inverted) Ordering.
    Solid and dashed curves correspond to the two variants of the
    analysis as described in the labels (notice that in the upper two
    panels the red dashed and the blue solid lines almost completely
    overlap).}
  \label{fig:chisq-glob26}
\end{pagefigure}

We start by presenting the results of the NuFIT~7.0 global fit.  For
the sake of completeness we list here the basics of our conventions:
\begin{itemize}
\item The parametrization of the relevant part of the $3\times 3$
  unitary leptonic mixing matrix~\cite{Maki:1962mu, Kobayashi:1973fv}
  is
  \begin{equation}
    \label{eq:U3m}
    U =
    \begin{pmatrix}
      1 & 0 & 0 \\
      0 & c_{23}  & {s_{23}} \\
      0 & -s_{23} & {c_{23}}
    \end{pmatrix}
    \cdot
    \begin{pmatrix}
      c_{13} & 0 & s_{13} e^{-i\dCP} \\
      0 & 1 & 0 \\
      -s_{13} e^{i\dCP} & 0 & c_{13}
    \end{pmatrix}
    \cdot
    \begin{pmatrix}
      c_{12} & s_{12} & 0 \\
      -s_{12} & c_{12} & 0 \\
      0 & 0 & 1
    \end{pmatrix}
  \end{equation}
  where $c_{ij} \equiv \cos\theta_{ij}$ and $s_{ij} \equiv
  \sin\theta_{ij}$, with angles $\theta_{ij} \in [0, \pi/2]$ and phase
  $\dCP \in [0, 2\pi]$, such that $\dCP \neq 0,\pi$ implies CP
  violation in neutrino oscillations in vacuum~\cite{Cabibbo:1977nk,
    Bilenky:1980cx, Barger:1980jm}.  The full leptonic mixing matrix
  for Dirac neutrinos is $U_\text{LEP}=U$ while for Majorana neutrinos
  $U_\text{LEP}=U \cdot \mathcal{P}$, with $\mathcal{P} =
  \diag(e^{i\alpha_1}, e^{i\alpha_2},1)$ inaccessible in neutrino
  oscillations~\cite{Bilenky:1980cx, Langacker:1986jv}.

\item We parametrize the two non-equivalent orderings for the neutrino
  masses, namely normal ordering (NO) with $m_1 < m_2 < m_3$, and
  inverted ordering (IO) with $m_3 < m_1 < m_2$; in terms of the mass
  difference
  \begin{equation}
    \Dmq_{3\ell}
    \quad \text{with}\quad
    \begin{cases}
      \ell = 1 & \text{for $\Dmq_{3\ell} > 0$: normal ordering (NO),} \\
      \ell = 2 & \text{for $\Dmq_{3\ell} < 0$: inverted ordering (IO).}
    \end{cases}
  \end{equation}

\item We present the results for two different variants of the global
  analysis which differ in how we include atmospheric neutrino
  results:
  \begin{itemize}
  \item with ATM-IC23: here, the only atmospheric neutrino information
    included is our own analysis of the IceCube/DeepCore atmospheric
    neutrino data recorded between
    2011-2019~\cite{IceCubeCollaboration:2023wtb}.

  \item with ATM-tables: here, we include the atmospheric neutrino
    results from Super-Kamiokande phases 1-5 (SK-atmos), from the
    9.3-year result from IceCube/DeepCore (IC24) and from 1.4
    Mton-year data in KM3NeT/ORCA (ORCA).  For those, we use their
    tabulated $\chi^2$ maps provided in Refs.~\cite{SKatm:data2024},
    \cite{IC:data2024}, and~\cite{ORCA_private}, respectively.
  \end{itemize}

\item The data included is listed in
  Appendix~\ref{sec:appendix-data26}.  In the following sections, we
  also show results of analyses including some subsets of the data and
  under some different assumptions.  For the sake of clarity, we list
  in Tab.~\ref{tab:abbrevs} some of the labels we use for the
  different data sets and combinations employed.
\end{itemize}
The resulting determination of the oscillation parameters in the form
of best-fit values as well as $1\sigma$ and $3\sigma$ confidence
intervals (relative to the local best-fit points in each ordering) is
listed in Table~\ref{tab:bfranges26} (see also
Fig.~\ref{fig:chisq-glob26} with the corresponding one-dimensional
$\Delta\chi^2$ curves).

\begin{pagefigure}\centering
  \includegraphics[width=0.81\textwidth]{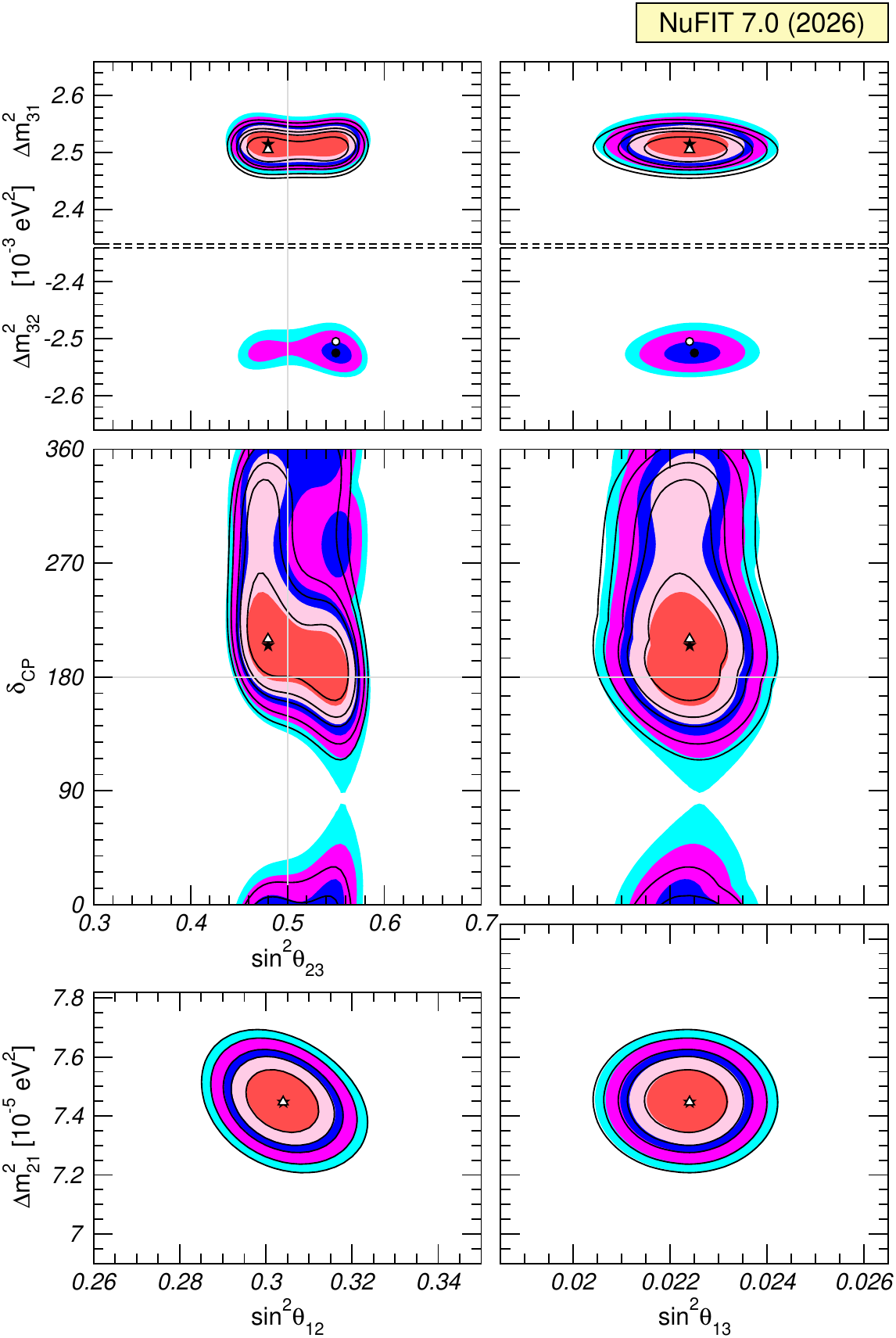}
  \caption{Global $3\nu$ oscillation analysis.  Each panel shows the
    two-dimensional projection of the allowed six-dimensional region
    after minimization with respect to the undisplayed parameters.
    The regions in the four lower panels are obtained from
    $\Delta\chi^2$ minimized with respect to the mass ordering.  The
    different contours correspond to $1\sigma$, 90\%, $2\sigma$, 99\%,
    $3\sigma$ CL (2 dof).  Colored regions (black contours) correspond
    to the analysis variant with ATM-IC23 (with ATM-tables).}
  \label{fig:region-glob26}
\end{pagefigure}

To illustrate the progress in precision since our last published
global analysis, namely NuFit~6.0~\cite{Esteban:2024eli}, we list below
the $3\sigma$ relative
precision of each parameter $x$, defined as $2(x^\text{up} -
x^\text{low}) / (x^\text{up} + x^\text{low})$, where $x^\text{up}$
($x^\text{low}$) is the upper (lower) bound on $x$ at the $3\sigma$
level:
\begin{equation}
  \label{eq:precision26-25}
  \begin{array}{lcc}
    \text{parameter} & \text{$3\sigma$ in NuFit~6.0} &
    \text{$3\sigma$ in NuFit~7.0}
    \\
    \hline
    \theta_{12}: & 13\%
    & 6.2\%
    \\
    \theta_{13:} & \left\{
    \begin{array}{lr}
      \text{NO} & 8.1\% ~[8.2\%]  \\
      \text{IO} & 7.8\% ~[7.9\%]
    \end{array}\right.
    &
    \left\{
    \begin{array}{lr}
      \text{NO} & 7.5\% ~[7.6\%]  \\
      \text{IO} & 7.1\% ~[7.2\%]
    \end{array}\right.
    \\
    \theta_{23}: & \left\{
    \begin{array}{lr}
      \text{NO} & 21\% ~[19\%]  \\
      \text{IO} & 20\% ~[18\%]
    \end{array}\right.
    &  18\% ~[17\%]
    \\
    \Dmq_{21}: & 15\%
    & 5.7\%
    \\
    |\Dmq_{3\ell}|: & \left\{
    \begin{array}{lr}
      \text{NO} & 5.6\% ~[5.1\%]  \\
      \text{IO} & 5.8\% ~[5.1\%]
    \end{array}\right.
    & \left\{
    \begin{array}{lr}
      \text{NO} & 3.7\% ~[3.6\%]  \\
      \text{IO} & 4.4\% ~[4.8\%]
    \end{array}\right.
    \\
    \dCP: & \left\{
    \begin{array}{lr}
      \text{NO} & 100\% ~[98\%]  \\
      \text{IO} & 54\% ~[55\%]
    \end{array}\right.
    & \left\{
    \begin{array}{lr}
      \text{NO} & 100\% ~[96\%]  \\
      \text{IO} & 49\% ~[47\%]
    \end{array}\right.
  \end{array}
\end{equation}
where the numbers between brackets show the impact of including the
ATM tables.  Given the non-Gaussianity of $\Delta\chi^2(\dCP)$, the
above estimated precision for $\dCP$ can only be taken as indicative,
in particular for NO.  The significant improvement on the precision in
the determination of $\Dmq_{21}$ and $\theta_{12}$ is driven by the
inclusion of JUNO results.

The correlation between these parameters is illustrated in
Fig.~\ref{fig:region-glob26} where we show two-dimensional projections
of the corresponding confidence regions\footnote{Additional figures
and tables corresponding to this global analysis can be found in the
NuFIT webpage~\cite{nufit}.}.

\begin{figure}[t]\centering
  \includegraphics[width=\textwidth]{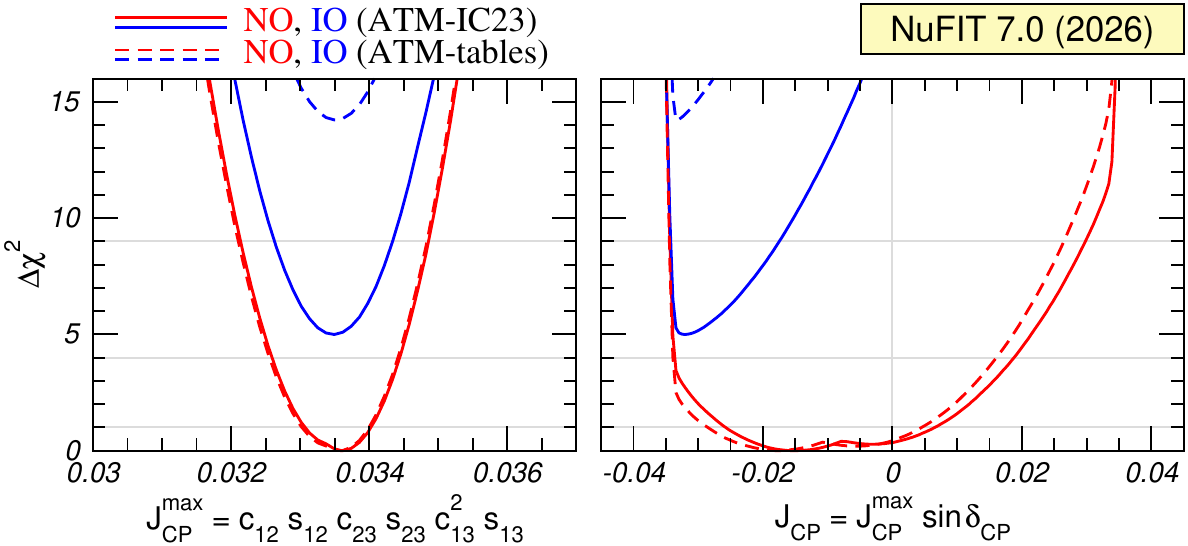}
  \caption{Dependence of the global $\Delta\chi^2$ function on the
    leptonic Jarlskog invariant.  The red (blue) curves are for NO (IO)}
  \label{fig:chisq-viola26}
\end{figure}

In addition, following the procedure introduced in
Ref.~\cite{GonzalezGarcia:2003qf} we derive the $3\sigma$ ranges on
the magnitude of the elements of the leptonic mixing matrix to be
\begin{equation}
  \begin{aligned}
    |U|_{3\sigma}^\text{w ATM-IC23} &=
    \begin{pmatrix}
      0.815 \to 0.835 &\qquad
      0.530 \to 0.560 &\qquad
      0.144 \to 0.155
      \\
      0.259 \to 0.495 &\qquad
      0.484 \to 0.677 &\qquad
      0.656 \to 0.754
      \\
      0.275 \to 0.506 &\qquad
      0.495 \to 0.685 &\qquad
      0.640 \to 0.739
    \end{pmatrix} \,,
    \\[1mm]
    |U|_{3\sigma}^\text{w ATM-tables} &=
    \begin{pmatrix}
      0.815 \to 0.835 &\qquad
      0.530 \to 0.560 &\qquad
      0.144 \to 0.155
      \\
      0.259 \to 0.492 &\qquad
      0.497 \to 0.676 &\qquad
      0.658 \to 0.752
      \\
      0.281 \to 0.506 &\qquad
      0.497 \to 0.675 &\qquad
      0.642 \to 0.738
    \end{pmatrix} \,.
  \end{aligned}
\end{equation}
These results imply that the leptonic Jarlskog
invariant~\cite{Krastev:1988yu} ---which provides a
parametrization-independent quantification of leptonic CP violation---
is:
\begin{equation}
  \label{eq:jcplep}
  \begin{split}
    J_\text{CP}
    &\equiv \Im\big[ U_{\alpha i} U_{\alpha j}^* U_{\beta i}^* U_{\beta j} \big]
    \\
    &\equiv J_\text{CP}^\text{max} \sin\dCP =
    \cos\theta_{12} \sin\theta_{12}
    \cos\theta_{23} \sin\theta_{23} \cos^2\theta_{13} \sin\theta_{13}
    \sin\dCP \,.
  \end{split}
\end{equation}
with
\begin{equation}
  \label{eq:jmax}
  J_\text{CP}^\text{max} = 0.0336_{-0.0005}^{+0.0004} \, (_{-0.0015}^{+0.0013}) \,.
\end{equation}
at $1\sigma$ ($3\sigma$) for both orderings (see also
Fig.~\ref{fig:chisq-viola26}).  Hence, $J_\text{CP}$ can be about 3
orders of magnitude larger (and still three orders of magnitude less
precisely determined) than the corresponding invariant in the quark
sector~\cite{Jarlskog:1985ht} presently determined to be
$J_\text{CP}^\text{quarks} = (3.12^{+0.13}_{-0.12}) \times
10^{-5}$~\cite{PDG}.

\section{The ``12'' sector after the new reactor results}
\label{sec:12}

Historically, the ``12'' sector of the standard 3$\nu$ oscillation
parametrization has been referred to as ``the solar parameters''.
This is so because the results from solar neutrino experiments were
pioneer and paramount in discovering and establishing the flavour
transitions of the electron neutrino state.  It is now more than
twenty years since it was robustly established that those were due to
the MSW~\cite{Mikheev:1986gs} adiabatic flavour evolution in the solar
matter, an effect mostly sensitive to the value of $\sin^2\theta_{12}$
and therefore able to determine the octant of $\theta_{12}$.  With a
mass splitting $\Dmq_{21}\simeq 7.4\times 10^{-5}~\eVq$, the
transitions of sub-MeV solar neutrinos occur in the regime of averaged
vacuum oscillations~\cite{Kaether:2010ag, Abdurashitov:2009tn,
  borexino:2018, Borexino:2017rsf}, while the transition of $^8$B
neutrinos proceeds via the MSW effect.  Consequently, solar neutrinos
have a limited sensitivity to the mass splitting.  In turn, a precise
determination of $\sin^2\theta_{12}$ emerged from the precise
measurement of the $^8$B flux in the real-time experiments
Super-Kamiokande and SNO~\cite{Super-Kamiokande:2023jbt,
  Aharmim:2011vm}.

\begin{figure}[t]\centering
  \includegraphics[width=0.9\textwidth]{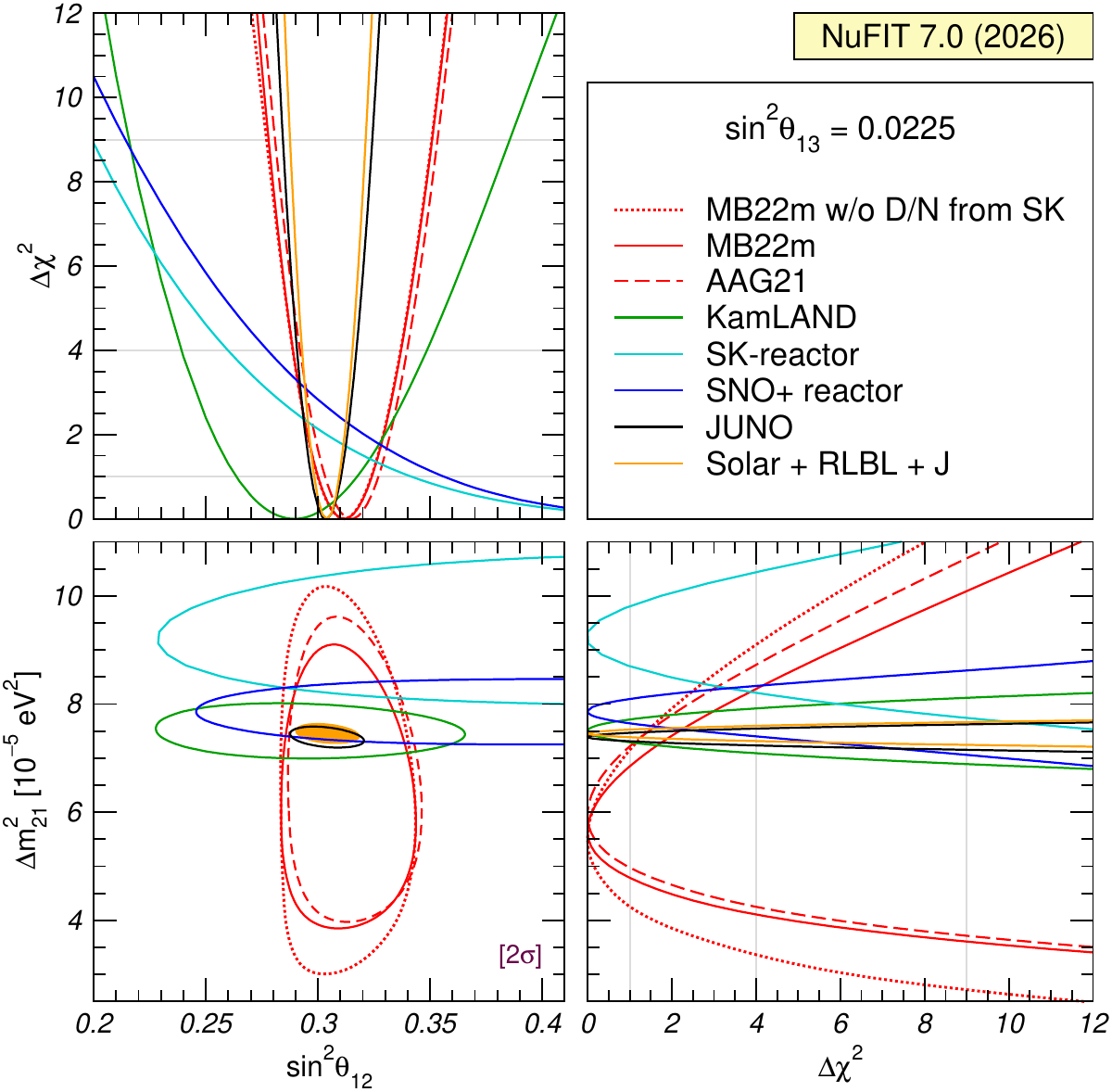}
  \caption{95\% (for 2 dof) allowed parameter regions (lower left
    panel), and the one-dimensional $\Delta\chi^2$ dependence on
    $\sin^2\theta_{12}$ after marginalizing over $\Dmq_{21}$ (upper
    panel) and $\Dmq_{21}$ after marginalizing over
    $\sin^2\theta_{12}$ (lower right panel) from the combined analysis
    of solar data and for the reactor experiments KamLAND, SNO+ reactor,
    SK-reactor, and JUNO as labeled in the figure.  For the solar
    analysis we present the results when using the MB22-met SSM model
    (full red lines) and the AAG21 SSM model (dashed red lines).  For
    the sake of comparison we also show the results with MB22-met
    model when no information on the D/N asymmetry from SK is included
    in the fit (dotted red lines).  In all cases $\theta_{13}$ has
    been fixed to $\sin^2\theta_{13}=0.0225$.  For the reactor
    analysis there is a quasi-degenerate region with
    $\sin^2\theta_{12}\rightarrow \cos^2\theta_{12}$.}
  \label{fig:sun-tension26}
\end{figure}

In the last decade, however, new results from solar neutrino
experiments relevant to the determination of the oscillation
parameters have been sparse.  Consequently, once the size of the
subdominant effects driven by $\theta_{13}$ was independently
constrained, the determined range of $\Dmq_{21}$ and $\theta_{12}$ has
been rather stable with additional ---though also minor--- changes
associated with refinements in the solar modeling.  In this respect,
no new solar neutrino data relevant for oscillation analyses have been
published since NuFIT~6.0\footnote{Results on solar neutrinos from
Super-Kamiokande phases V-VII have been publicly shown (see for
example Ref.~\cite{SNO+poster:nu24}) but without enough information to
perform an analysis.  Needless to say, once that is available we will
include it in our global fit.}  which already employed the newest
generation of Standard Solar Models~\cite{Magg:2022rxb} (SSMs), thus
the allowed region of $\Dmq_{21}$ and $\theta_{12}$ from the analysis
of solar neutrino data has not changed.  This allowed region is shown
in Fig.~\ref{fig:sun-tension26} at 95\% CL for the two extreme
variants of the SSMs, MB22m and AAG21, which differ in the solar
element abundances assumed (with MB22m providing a better description
of helioseismology results).

Complementary determination of the ``12'' parameters is provided by
the analysis of data of reactor $\bar\nu_e$ disappearance over
distances ${\cal O}(10^2\,\text{km})$.  In these experiments, flavour
transitions occur via oscillations which for all practical purposes
can be considered to be in vacuum, providing a much more sensitive
probe of $\Dmq_{21}$.  This route was pioneered by KamLAND which
produced its final results in 2013~\cite{Gando:2013nba}.  For more
than one decade, it provided leading precision in the determination of
$\Dmq_{21}$.  Conversely, within its statistics, and the octant
ambiguity inherent to vacuum oscillations in the dominant 2$\nu$
limit, its determination of $\sin^2\theta_{12}$ was subdominant to
that of solar neutrinos.

Contrary to solar neutrinos, the observation of ``12'' oscillations in
reactor experiments has undergone a major transformation since
NuFIT~6.0.  Most importantly, JUNO successfully started their physics
runs and released their results with 59.1~\cite{JUNO:2025gmd} and
207.2~\cite{JUNO:2026tap} days of exposure.  Extensive details of our
implementation of the likelihood function for JUNO can be found in
Ref.~\cite{Esteban:2026phq} which has changed very little in the
207.2-day analysis besides the new data and binning.  Most relevant
changes are that the total geoneutrino rate is left unconstrained, the
reduction of the estimated residual $\Nuc{9}{Li} \big/ \Nuc{8}{He}$
background from 4.3 to 1.05 events per day before the fit, the
introduction of a new cut to reject accidental coincidences, and the
reduction in the uncertainty on the positron energy nonlinearity from
1\% to 0.6\%.  In addition, SNO+ reported new results on reactor
antineutrino oscillations using data acquired from May 2022 through
July 2025~\cite{SNO:2025chx}.  And, very recently, Super-Kamiokande
has published their analysis of reactor electron antineutrino data
using data from SK-Gd, with a total exposure of 411.52 live
days~\cite{Super-Kamiokande:2026rrv}.  The main input difference in
the analysis of Super-Kamiokande with respect to the other reactor
experiments is that, following the details provided by the
collaboration, we employ the reactor flux model which they call
``Huber-Kopeikin'' which combines the predictions of
Refs.~\cite{Huber:2011wv, Kopeikin:2021ugh} in the 2--8 MeV range with
those from Ref.~\cite{Estienne:2019ujo} above 8 MeV (uncertainties
associated to choosing the reactor model are
minor~\cite{Super-Kamiokande:2026rrv}).

The results of our analysis of the spectra of these three experiments
are shown in Fig.~\ref{fig:sun-tension26}.  The figure clearly
illustrates that, once the octant of $\theta_{12}$ is resolved with
the solar neutrino analysis, the precision in both $\Dmq_{21}$ and
$\sin^2\theta_{12}$ is driven by reactor experiments, in particular
JUNO.  From analyzing JUNO data alone with fixed $\theta_{13}$ and
marginalizing over $\Dmq_{3\ell}$, we find the following allowed
parameter values within $1\sigma$
\begin{equation}
  \begin{aligned}
    \sin^2 \theta_{12}
    &=0.3034_{-0.0064}^{+0.0069} \,,
    \qquad \theta_{12} = 33.42_{-0.40}^{+0.43} \,,
    \\[2mm]
    \Dmq_{21}
    &= (7.388_{-0.076}^{+0.079})\times 10^{-5}~\eVq \,.
  \end{aligned}
  \label{eq:solarparjuno}
\end{equation}
To be compared with the corresponding determination from the global
analysis in Table~\ref{tab:bfranges26}.

Still, as seen in the figure the results of the different
determinations show some spread in the best fit value of $\Dmq_{21}$,
and while the JUNO best fit is well aligned with that of KamLAND, both
SNO+ and more prominently Super-Kamiokande, favour higher values.
Historically, since KamLAND reached its ultimate precision the
comparison of the solar and KamLAND results showed a tension in the
determination of $\Dmq_{21}$.  This so-called ``solar-reactor
tension'', driven by the favoured lower value of $\Dmq_{21}$ in the
solar analysis, could be traced to the fact that the \Nuc{8}{B}
measurements performed by SNO, SK and Borexino showed no clear
evidence of the low-energy spectral turn-up expected in the standard
LMA-MSW~\cite{Wolfenstein:1977ue, Mikheev:1986gs} solution for the
value of $\Dmq_{21}$ favored by KamLAND; and to the observation of a
non-vanishing day-night asymmetry in SK, whose size was larger than
the one predicted for the $\Dmq_{21}$ value indicated by KamLAND.
While the latest results from Super-Kamiokande reduced the
solar-reactor tension below 2$\sigma$, we are now observing the
emergence of a new tension in the ``12'' sector among the reactor
results themselves.

More quantitatively, we have studied the compatibility of results of
the different experiments with the parameter goodness-of-fit
(PG)~\cite{Maltoni:2003cu} test.  Fixing $\theta_{13}$, each of the
data sets has $n=2$ degrees of freedom and so does the combination of
each set pair.  Altogether we find:
\begin{equation}
  \begin{array}{l|c|c|c}
    \text{Data} & \chi^2_\text{PG}  & \text{$p$-value} & \#\sigma\\
    \hline
    \text{JUNO vs solar} &  2.17 & 0.34 & 0.96\\
    \text{JUNO vs SNO+ reactor}   & 5.52 & 0.063 & 1.9\\
    \text{JUNO vs SK-reactor}&  16.39 &2.76\times 10^{-4}& 3.6 \\
    \text{JUNO vs KamLAND}& 0.452 & 0.80 & 0.25\\
    \text{solar vs RLBL+J} & 2.43 & 0.29& 1.0
  \end{array}
  \label{eq:pgtest12}
\end{equation}
Our comparison focuses on the compatibility of individual experiments
with JUNO, which is the data set dominating the combined fit; the
combined reactor data versus solar is shown in the last line of the
table.  All experiments are in good agreement with JUNO, with the
exception of SK-reactor (and less significantly SNO+) that are in
tension at the 3.6$\sigma$ (1.9$\sigma$) level.  This tension emerges
from the preference for a large value of $\Dmq_{21}$ as visible in
Fig.~\ref{fig:sun-tension26}.  While the older solar-reactor tension
could be interpreted as a hint for new physics, in particular in the
neutrino propagation, it is difficult to foresee a physical
interpretation of the current tension between JUNO and other reactor
experiments.  To estimate the impact of the stronger SK-reactor vs
JUNO tension in the determination of the ``12'' parameters, we have
performed a fit without the inclusion of the SK-reactor data.  It
gives, at 1$\sigma$
\begin{equation}
  \begin{aligned}
    \sin^2 \theta_{12}
    &=0.3043_{-0.0056}^{+0.0057} \,,
    \qquad \theta_{12} = 33.48_{-0.35}^{+0.35} \,,
    \\[2mm]
    \Dmq_{21}
    &= (7.419_{-0.072}^{+0.069})\times 10^{-5}~\eVq \,.
  \end{aligned}
\end{equation}
Comparing with the corresponding determination from the global
analysis in Table~\ref{tab:bfranges26}, we find that the main impact
of including SK-reactor data in the analysis is a small upwards shift
of the allowed range of $\Dmq_{21}$ by $0.03\times 10^{-5}~\eVq$ (by
about 0.5$\sigma$), while the impact on $\theta_{12}$ is even more
marginal.

\section{Mixing in the ``\texorpdfstring{$\boldsymbol{3\ell}$}{3l}'' sector: \texorpdfstring{$\boldsymbol{\theta_{23}}$}{theta23},
  \texorpdfstring{$\boldsymbol{\theta_{13}}$}{theta13}
  and \texorpdfstring{$\boldsymbol{\dCP}$}{deltaCP}}
\label{sec:cpt23}

\begin{figure}[t]\centering
  \includegraphics[width=\textwidth]{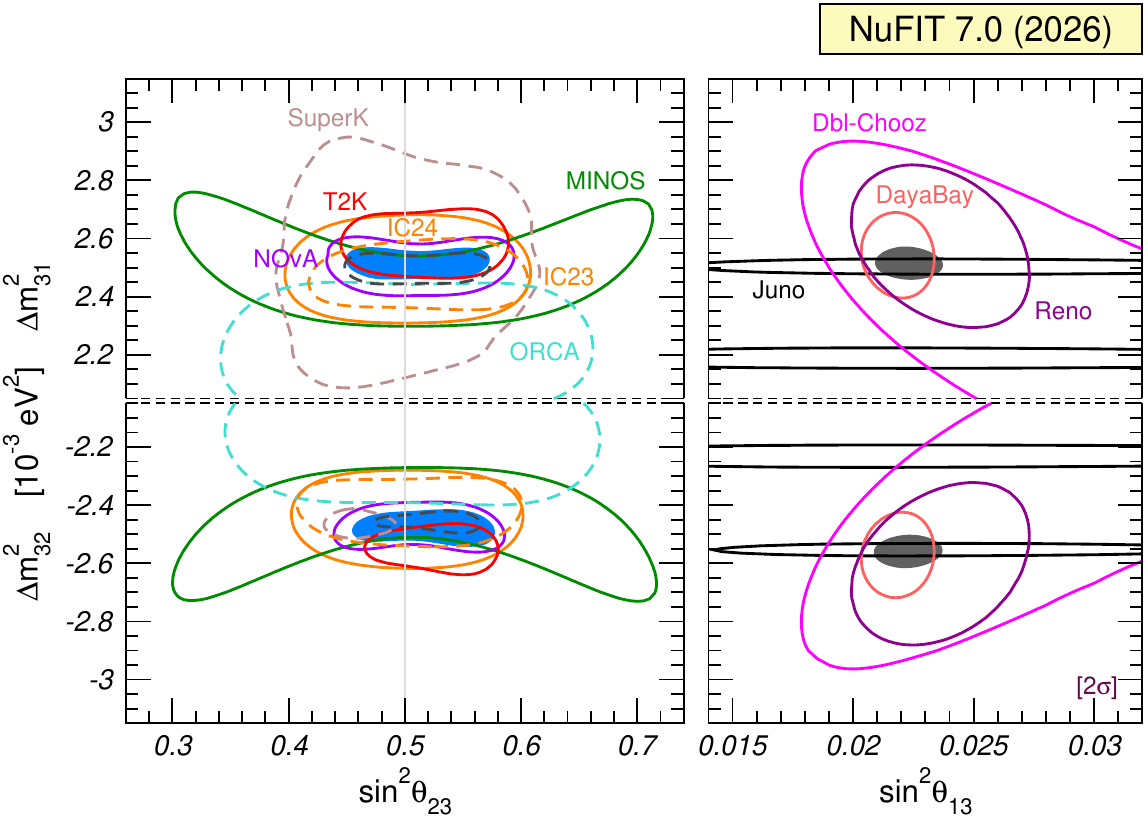}
  \caption{Confidence regions at 95.45\% CL (2~dof) in the plane of
    $\sin^2\theta_{23}$ ($\sin^2\theta_{13}$) and $\Dmq_{3\ell}$ in
    the left (right) panels for different data sets as labeled in the
    figure.  For the LBL data shown in the left panels we use both
    appearance and disappearance data; the colored region corresponds
    to the combination of these accelerator data with IC23, whereas
    the black-dashed contour corresponds to the combination with IC24,
    Super-Kamiokande and ORCA (\textit{i.e.}, with ATM-tables).  A
    prior on $\theta_{13}$ is included to account for the reactor
    constraint.  The right panels show regions using data from reactor
    experiments (contours), and their combination (dark-grey regions).
    In all panels a prior on $\Dmq_{21}$ and $\theta_{12}$ is imposed.
    Contours are defined with respect to the global minimum of the two
    orderings for each data set.}
  \label{fig:regions-dis}
\end{figure}

\begin{figure}[t]\centering
  \includegraphics[width=\textwidth]{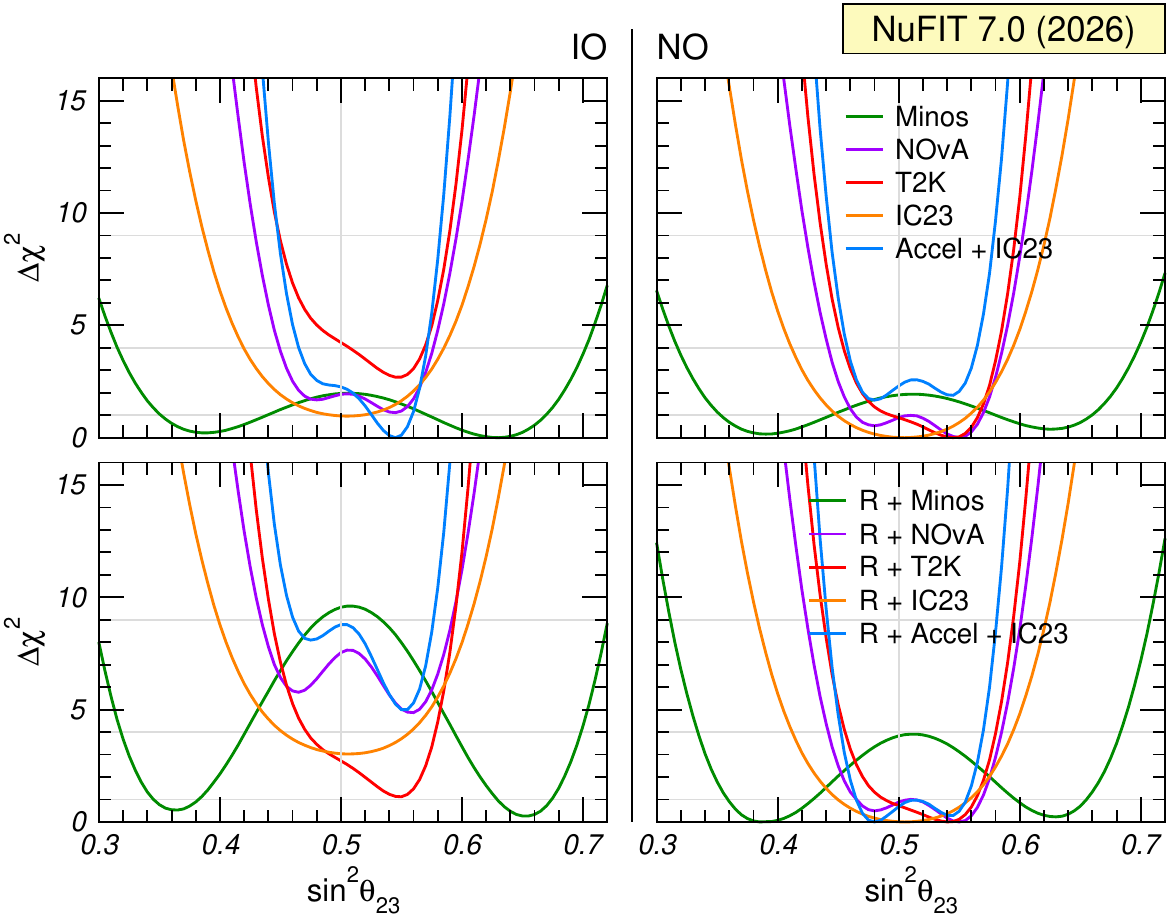}
  \caption{$\Delta\chi^2$ profiles as a function of
    $\sin^2\theta_{23}$ from MINOS (green), NOvA (purple), T2K (red),
    IceCube (orange) and their combination (light-blue).  Left (right)
    panels are for IO (NO); for each experiment $\Delta\chi^2$ is
    defined with respect to the global minimum of the two orderings.
    The upper panels show the 1-dimensional $\Delta\chi^2$ from LBL
    and IC data after imposing a prior on $\theta_{13}$ to account for
    reactor bounds.  The lower panels show the corresponding
    determination when the full information from reactor experiments
    including $\Dmq_{3\ell}$ is used in the combination.  Accelerator
    data include appearance and disappearance data; in all panels a
    prior $\Dmq_{21}$ and $\theta_{12}$ is imposed.}
  \label{fig:chisq-t23}
\end{figure}

Moving to the ``$3\ell$'' sector, we start discussing in this section
the status of the mixing parameters $\theta_{23},\theta_{13}$ and
$\dCP$.  The determination of the mixing angles $\theta_{23}$ and
$\theta_{13}$ is summarized in Fig.~\ref{fig:regions-dis}.  The
determination of the latter has not changed significantly since
NuFIT~6.0, being dominated by Daya Bay with a secondary contribution
from RENO.  For $\theta_{23}$ we see an interplay of several data sets
with comparable precision.

The determination of $\theta_{23}$ from the individual experiments is
highlighted in Fig.~\ref{fig:chisq-t23}, showing $\Delta\chi^2$
profiles as a function of $\sin^2\theta_{23}$.  We notice that NOvA
and T2K confine the mixing roughly to the range $0.48 \lesssim
\sin^2\theta_{23} \lesssim 0.54$ at $2\sigma$, with IceCube only being
slightly less constraining.  In contrast, MINOS allows a much wider
range, indicating preference for deviation from maximal mixing of
order $|\sin^2\theta_{23} - 0.5| \simeq 0.15$.  While the preference
for non-maximal mixing is well below $2\sigma$ for MINOS by itself
(upper panels of Fig.~\ref{fig:chisq-t23}), maximal mixing becomes
disfavoured with $\Delta\chi^2 \approx 6.6$ for NO and even $\approx
11.2$ for IO after combining MINOS with reactor data (lower panels of
Fig.~\ref{fig:chisq-t23}).  This amplified exclusion of maximality
emerges from the correlation between $\sin^2\theta_{23}$ and
$\Dmq_{3\ell}$ visible in Fig.~\ref{fig:regions-dis} and the accurate
determination of $\Dmq_{3\ell}$ from reactor data.\footnote{Our MINOS
analysis is based on a combined MINOS/MINOS+ exposure of $16.36\times
10^{20}$~POT for $\nu_\mu$ disappearance~\cite{MINOS:2017cae}, using
the public code released together with that publication, plus
$3.36\times 10^{20}$~POT in antineutrino mode.  Latest results shown
at Neutrino 2026~\cite{MINOS:nu26} are based on $23.76\times
10^{20}$~POT.  Currently, there is not sufficient information
available to reproduce these results.  However, we obtain consistent
results with that analysis within $\simeq 2$ units in $\chi^2$.}
Since the other LBL experiments prefer the region close to maximal
mixing, a tension emerges, which is smaller in NO than in IO. This
effect contributes to the preference for NO in the global fit, to be
discussed below.

\begin{table}[t]\centering
  \begin{tabular}{|lr|ccc|ccc|}
    \hline
    \multicolumn{2}{|c|}{$\sin^2\theta_{13} = 0.0225$}
    & \multicolumn{3}{c|}{with RMBL+J prior}
    & \multicolumn{3}{c|}{w/o RMBL+J prior}
    \\
    \cline{1-2}
    Combination & Ord.
    & $\cPGpl$ & $p$-val & $\#\sigma$
    & $\chi^2_\text{PG}$ & $p$-val & $\#\sigma$
    \\
    \hline\hline
    MINOS vs NOvA & NO & 3.63 & 0.191 & 1.3  & 3.20 & 0.362 & 0.9
    \\
    & IO & 8.34 & 0.018 & 2.4 & 3.31 & 0.346 & 0.9
    \\
    \hline
    MINOS vs T2K & NO & 5.23 & 0.083 & 1.7 & 6.79 & 0.079 & 1.8
    \\
    & IO & 8.79 & 0.014 & 2.5 & 6.12 & 0.106 & 1.6
    \\
    \hline
    NOvA vs T2K & NO & 7.58 & 0.027 & 2.2 & 8.37 & 0.039 & 2.1
    \\
    & IO & 1.15 & 0.660 & 0.4 & 1.50 & 0.683 & 0.4
    \\
    \hline
  \end{tabular}
  \caption{PG analysis for pairwise compatibility of the accelerator
    experiments MINOS, NOvA, T2K within a given mass ordering.  For
    the prior-constrained \PGpl\ test~\cite{Coloma:2026cyb} in the
    central part of the table we impose the constraint from reactor
    experiments on $|\Dmq_{3\ell}|$.  The right-most columns show the
    standard PG analysis of the accelerator experiments without
    imposing the reactor constraint.  We give the value of the test
    statistic, the $p$-value, and its conversion to the number of
    sigmas; and we fix $\sin^2\theta_{13} = 0.0225$ as well as the
    ``12'' parameters in the analysis.}
  \label{tab:PG_acc}
\end{table}

We quantify this in table~\ref{tab:PG_acc}, where we test the pairwise
compatibility of MINOS, NOvA and T2K.  We do so in two different ways.
On the one hand, without imposing the reactor constraint on
$|\Dmq_{3\ell}|$, for which we use a standard PG
test~\cite{Maltoni:2003cu}.  On the other hand, imposing the reactor
constraint on $|\Dmq_{3\ell}|$.  In this case, the standard PG test
cannot be applied, and we adopt the modified PG-test \PGpl\ proposed
in~\cite{Coloma:2026cyb}, which is suitable for a
``prior-constrained'' consistency analysis.  Details on the \PGpl\ can
be found in appendix~\ref{sec:PGacc}, where we show also results for
the alternative tests \PGst\ and \LRT\ from~\cite{Coloma:2026cyb} that
give very similar results.  We see from the NOvA vs MINOS as well as
T2K vs MINOS tests a clearly better compatibility for NO than for IO.
This emerges from the MINOS preference for non-maximal mixing when
imposing the reactor constraint, which is in tension with the
maximality preference from NOvA and T2K.  The tension is significantly
larger with the \PGpl\ test, that includes reactor data; than with the
PG test, that does not include it and shows essentially the same
compatibility for both orderings.  This highlights the relevant
interplay among reactor and accelerator data to determine quantities
other than $|\Dmq_{3\ell}|$.

\begin{figure}[t]\centering \includegraphics[width=\textwidth]{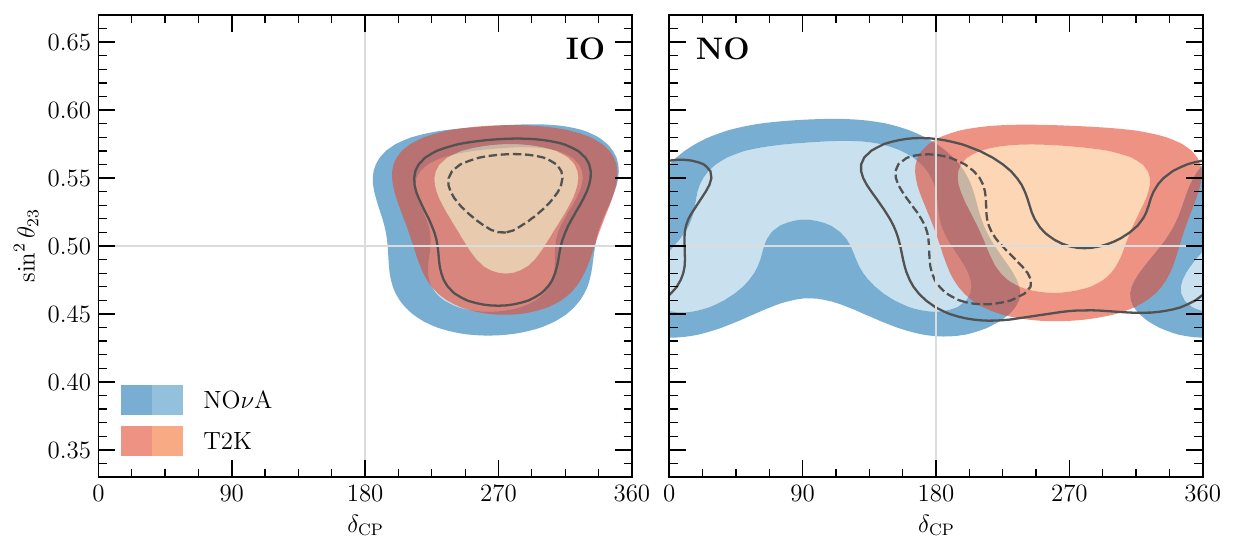}
  \caption{$1\sigma$ and $2\sigma$ allowed regions (2 dof) for T2K
    (red shading), NOvA (blue shading) and their combination (black
    contours).  Contours are defined with respect to the local minimum
    for IO (left) or NO (right).  We fix $\sin^2\theta_{13}=0.0225$ as
    well as the solar parameters and minimize with respect to
    $|\Dmq_{3\ell}|$.}
  \label{fig:T2KvsNOvA}
\end{figure}

In the global analysis, no significant deviation from maximal mixing
is found for NO while for IO the best fit is in the second octant
around $\theta_{23} \approx 48^\circ$, with the lower octant
disfavoured by 3 (2.5) units in $\chi^2$ for the analysis with
ATM-IC23 (with ATM-tables).  This slight preference is mostly driven
by T2K and NOvA appearance data, which prefer the second octant for
IO, see Fig.~\ref{fig:T2KvsNOvA}.

\begin{figure}[t]\centering
  \includegraphics[width=\textwidth]{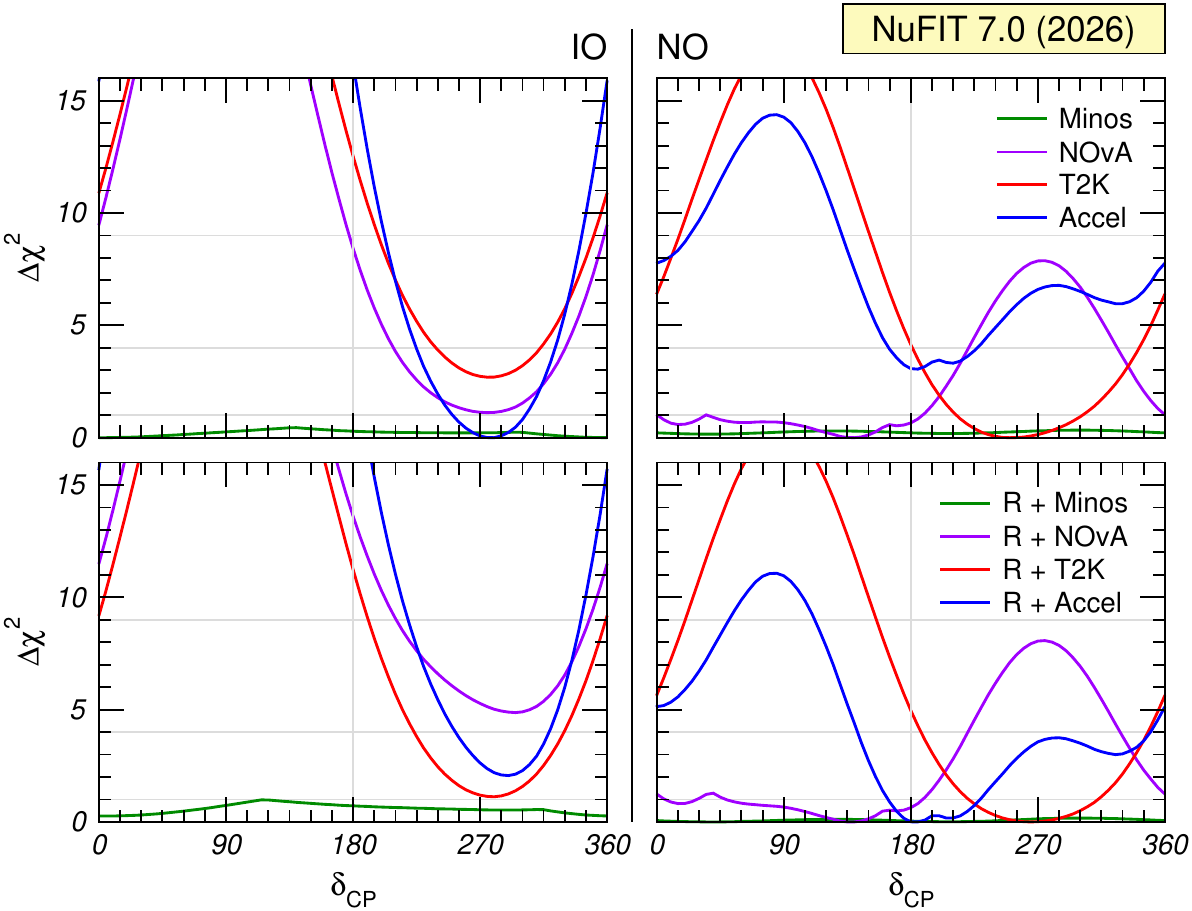}
  \caption{$\Delta\chi^2$ profiles as a function of $\dCP$ for
    different data sets and combinations as labeled in the figure.  In
    the curves where the reactors $R$ are not included in the
    combination we have fixed $\sin^2\theta_{13} = 0.0224$ as well as
    the solar parameters and minimized with respect to $\theta_{23}$
    and $|\Dmq_{3\ell}|$.  When the reactors are included
    $\theta_{13}$ is also marginalized.  Left (right) panels are for
    IO (NO) and $\Delta\chi^2$ is shown with respect to the global
    best-fit point for each curve.}
  \label{fig:dcp26}
\end{figure}

The determination of the complex phase $\dCP$ is dominated by the
$\nu_\mu\to\nu_e$ appearance data from T2K and NOvA, as illustrated in
Figs.~\ref{fig:T2KvsNOvA} and~\ref{fig:dcp26}.  As in previous
analyses, for IO the two experiments line up and provide a clear
preference for a maximally CP violating value around $\dCP \simeq
270^\circ - 280^\circ$.  In the global analysis for IO, CP
conservation is disfavoured by $\Delta\chi^2 =14.2(18.9)$ with respect
to the best fit for the analysis with ATM-IC23 (with ATM-tables).  For
NO, T2K and NOvA prefer different regions in the $\dCP -
\sin^2\theta_{23}$ plane, as shown in Fig.~\ref{fig:T2KvsNOvA}.  The
status of this ``tension'' has hardly changed since our NuFIT~6.0
analysis.  We quantify it in Tab.~\ref{tab:PG_acc}, in the rows
showing the T2K versus NOvA compatibility, showing $p$-values for NO
of around 2.7\% (4\%) in the reactor-constrained (unconstrained)
analysis, corresponding to 2.2$\sigma$ (2.1$\sigma$), a significance
similar to that of the MINOS non-maximality tension in IO.

\section{Neutrino mass ordering}
\label{sec:mo}

We discuss now the determination of the neutrino mass ordering from
the global combination of data.  Importantly, none of the available
experiments has a significant sensitivity to the MO on its own, with
the Super-K atmospheric table providing the largest single-experiment
discrimination ($\Delta\chi^2_\IOmNO =5.69$).  Consequently, the
final result is strongly dominated by combination effects.

In what follows, we present the discussion according to the two
physical effects which allow to discriminate between NO and IO with
neutrino oscillation data: ($i$) the MSW matter
effect~\cite{Wolfenstein:1977ue, Mikheev:1986gs, Langacker:1986jv},
and ($ii$) the combination of $\nu_\mu/\bar\nu_\mu$ and $\bar\nu_e$
disappearance measurements with percent-level
accuracy~\cite{Nunokawa:2005nx} (see also \cite{Choubey:2003qx,
  deGouvea:2005hk}); we denote this effect by ``$ee/\mu\mu$-synergy''
below.  The MSW effect can be explored directly with $\nu_\mu\to
\nu_e$ oscillation searches in LBL experiments, and appearance data in
T2K and NOvA in principle provide sensitivity to this effect.  In
addition, as we discuss below, atmospheric neutrino data provide
sensitivity to the MO via a combination of both the matter effect and
the $ee/\mu\mu$-synergy.  We summarize the global status of the MO
determination in subsection~\ref{sec:mo-summary}.

\subsection{Status of $\nu_e$ appearance  in T2K and NOvA}
\label{sec:lblap}

The impact of T2K and NOvA appearance data is shown in
Fig.~\ref{fig:dcp26}.  In the upper panels, we show the accelerator
data for fixed $\theta_{13}$.  Both T2K and NOvA on their own show a
slight preference for NO, with $\Delta\chi^2_\IOmNO$ of about
2.7 and 1, respectively.  However, due to the different preferred
regions in the $\dCP - \sin^2\theta_{23}$ plane shown in
Fig.~\ref{fig:T2KvsNOvA}, in the combination a preference for IO
emerges.  The combined LBL data with constrained $\theta_{13}$ leads
to a preference for IO with $\Delta\chi^2_\IOmNO \approx -3.2$ .
We have commented on the status of the slight tension between NOvA and
T2K for NO at the end of Sec.~\ref{sec:cpt23}, and it is quantified by
the PG tests in Tab.~\ref{tab:PG_acc}.

\subsection{The effect of $\nu_\mu/\bar\nu_\mu$ and
  $\bar\nu_e$ disappearance measurements}
\label{sec:reaclbl}

\begin{figure}[t]\centering
  \includegraphics[width=\textwidth]{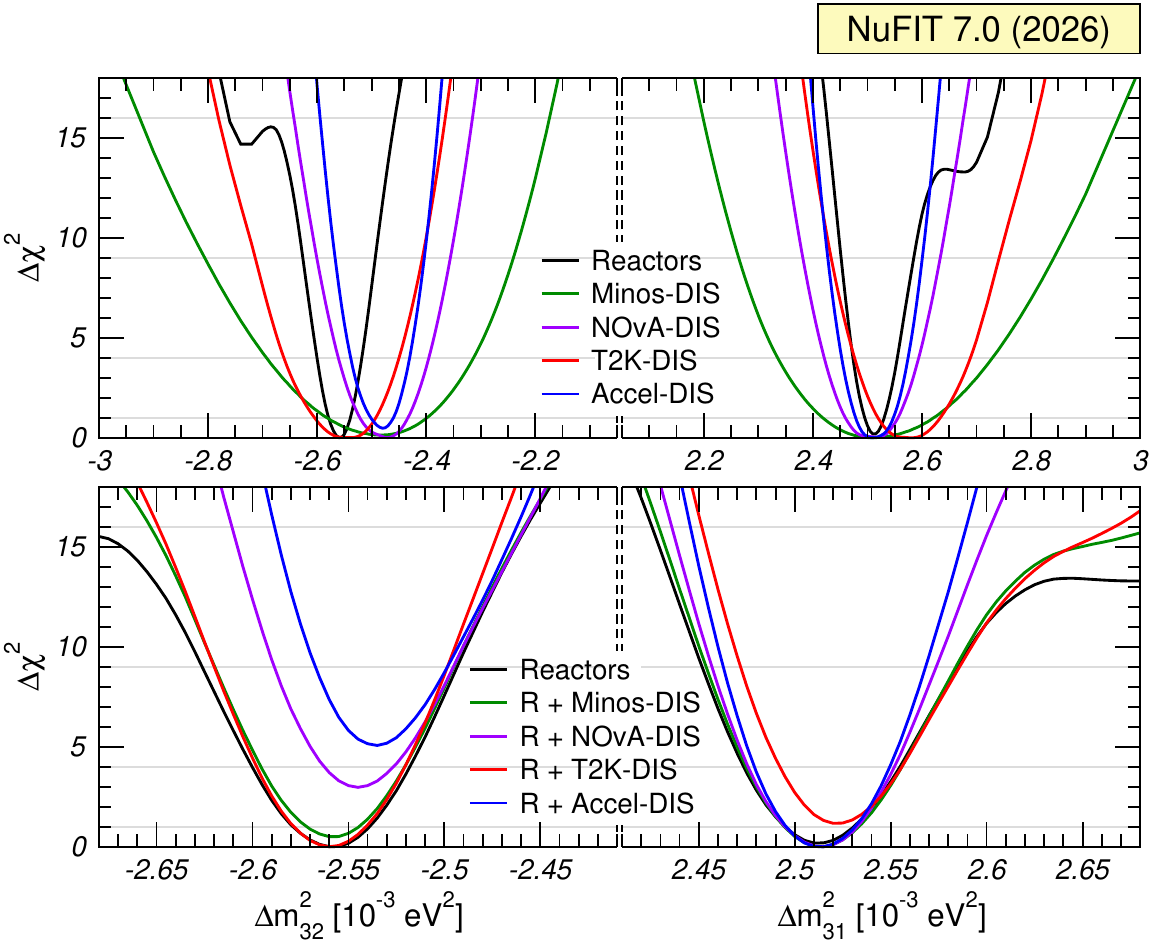}
  \caption{$\Delta\chi^2$ profiles as a function of $\Dmq_{3\ell}$ for
    different data sets and combinations as labeled in the figures,
    focusing on LBL $\nu_\mu/\bar\nu_\mu$ disappearance data.  In the
    curves where the reactors $R$ are not included in the combination
    we have fixed $\sin^2\theta_{13}$ as well as the solar parameters
    and minimized with respect to $\theta_{23}$ and $\dCP$.  When the
    reactors are included $\theta_{13}$ is also marginalized.
    $\Delta\chi^2$ is shown with respect to the global best-fit point
    (IO or NO) for each curve.  Note the different scales for upper
    and lower panels.}
  \label{fig:chisq-dma-LBL}
\end{figure}

Although present already in previous global analyses, the
$ee/\mu\mu$-synergy effect has become more important with the recent
JUNO result based on 207 days of data taking~\cite{JUNO:2026tap} and
its impact in the determination of $|\Dmq_{3\ell}|$.  We discuss first
the effect from the reactor-accelerator combination; the importance of
this effect for reactor-atmospheric neutrino combination is discussed
in the next subsection.  In Fig.~\ref{fig:chisq-dma-LBL} we show the
constraint from the combination of medium-baseline reactor experiments
(Daya Bay, RENO, Double-Chooz) and JUNO as the black curve.  JUNO on
its own still shows a number of local minima in the $\chi^2$ profile
as a function of $|\Dmq_{3\ell}|$, two of which are visible in the
right panels of Fig.~\ref{fig:regions-dis}.  The combination with
other reactor data (most importantly Daya Bay) selects the correct
minimum, whereas the final precision is then mostly determined by
JUNO.  The black curve in Fig.~\ref{fig:chisq-dma-LBL} leads to a
$1\sigma$ error of about 0.78\% in $|\Dmq_{3\ell}|$.  However, the
figure also shows that the minima of reactor data for NO and IO are
nearly perfectly degenerate, providing no sensitivity to the MO on
their own.

The coloured curves in Fig.~\ref{fig:chisq-dma-LBL} show the
determination of $|\Dmq_{3\ell}|$ from the MINOS, NOvA, and T2K
$\nu_\mu/\bar\nu_\mu$ disappearance data and their combination.  From
the upper panel we see that again their minima are quasi-degenerate
with respect to the mass ordering.  The lower panel shows that the
combination with reactor data can remove the degeneracy and
discriminate between the orderings, with the combined R+accel-DIS set
providing preference for NO with
\begin{equation}
  \Delta\chi^2_\IOmNO \approx 5 \qquad\text{Accel (disapp.) + RMBL+J }\,.
  \label{eq:dchi2morlbl}
\end{equation}
In the following we highlight a few aspects of this result.

First we note that, as discussed above, the accelerator appearance
data prefer IO, which reduces the preference for NO when the full
accelerator data is used.  This can be appreciated by comparing the MO
offset shown in the lower panels of Fig.~\ref{fig:chisq-dma-LBL}
(R+Accel-DIS) with the one from Fig.~\ref{fig:dcp26} (R+Accel) leading
to
\begin{equation}\label{eq:MO-Acc-Rea}
  \Delta\chi^2_\IOmNO = 2.1
  \qquad
  \text{Accel (disapp.+app.) + RMBL+J} \,.
\end{equation}

Second, we stress that the final result emerges from the non-trivial
combination of several measurements, all at the percent-level
accuracy.  As an example, if we only combine T2K and reactor data a
slight preference for IO emerges (red curves, bottom panels of
Fig.~\ref{fig:chisq-dma-LBL}).  As another example, MINOS data
combined with reactors provides basically no MO discrimination (green
curves, bottom panels of Fig.~\ref{fig:chisq-dma-LBL}), however, due
to the non-trivial correlation in the
$(\sin^2\theta_{23},\Dmq_{3\ell})$ plane visible in the right panels
of Fig.~\ref{fig:regions-dis}, MINOS does contribute notably to the
combined Acc-vs-reactor result.

\begin{figure}[t]\centering
  \includegraphics[width=0.9\textwidth]{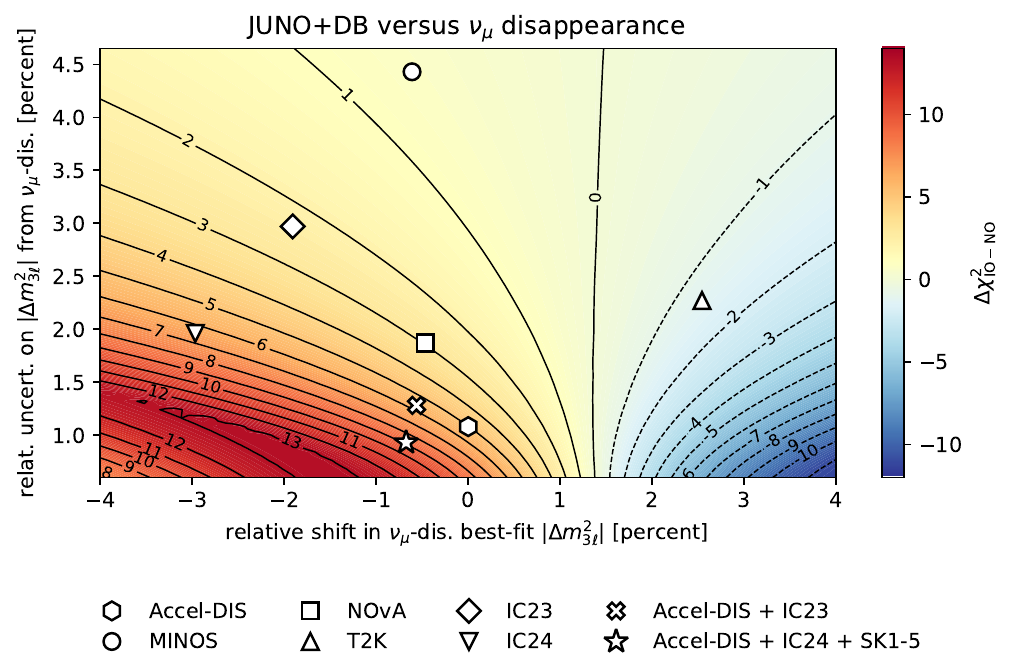}
  \caption{Contours of $\Delta\chi^2_\IOmNO$ from the
    combination of JUNO + Daya Bay with $\nu_\mu$ disappearance data.
    The horizontal axis shows a common shift of $|\Dmq_{3\ell}|$ best
    fit points relative to the current LBL best fit point.  The
    vertical axis shows the $1\sigma$ uncertainty of the
    $|\Dmq_{3\ell}|$ determination from $\nu_\mu$ disappearance.
    Values for both axes are given in percent with respect to the
    NO/IO mean value.  The values indicated by symbols in the plot
    correspond to the current results of various $\nu_\mu$ data sets.
    We do not show SK-atm and ORCA in this figure, as their
    non-Gaussian $\chi^2$ shapes do not allow to identify a
    meaningfull $1\sigma$ uncertainty; in addition the ORCA best fit
    point would be located far outside the shown range.}
  \label{fig:MO-contour}
\end{figure}

The synergy effect is further illustrated in
Fig.~\ref{fig:MO-contour}.  The colour coding and the black contour
curves indicate the value of $\Delta\chi^2_\IOmNO$ when a hypothetical
determination of $|\Dmq_{3\ell}|$ from a $\nu_\mu$-disappearance
measurement is combined with the current determination from reactor
data, as a function of the assumed best fit point from the $\nu_\mu$
measurement shown on the horizontal axis (as a shift relative to the
actual obtained value from the combined accelerator data) and the
$1\sigma$ accuracy of the $\nu_\mu$ measurement on the vertical axis.
The symbols indicate the actual results of various data
sets.\footnote{The shift shown on the horizontal axis assumes the same
shift in $|\Dmq_{3\ell}|$ for both orderings.  The actual observed
best fit points for a given data set in general do not have the same
shifts for IO and NO.  In order to place the symbols on the axis we
calculate an effective shift, which produces the same
$\Delta\chi^2_\IOmNO$ as the actually observed shifts.}  From the
figure we read that the precision in the different experiments ranges
from 1\% to 4.5\%, while a shift on the exact position of the best fit
point by 1\% to 3\% may already flip the preference for the
ordering~\cite{Machado:2026shm}.  Furthermore, we note a certain
spread of the various best fit points (compare also
Fig.~\ref{fig:chisq-dma-LBL}), which impacts the final result of the
combination.  This highlights that this effect emerges from a combined
analysis of several experiments with percent-level precision, meaning
that systematics in each experiment have to be under control at that
level for the result to be robust.  In the context of $|\Dmq_{3\ell}|$
measurements in $\nu_\mu$ disappearance experiments, this includes
determining the neutrino energy (and baseline for atmospheric
experiments) near the oscillation minimum, which depends on
neutrino--nucleus interaction modelling and on the detector response
(see, \textit{e.g.}, Refs.~\cite{Coloma:2013rqa, Ankowski:2015kya}).
A bias of a few percent in the reconstructed energy translates into a
comparable shift of $|\Dmq_{3\ell}|$, enough to flip the ordering
preference in Fig.~\ref{fig:MO-contour}.  Since the energy
reconstruction differs among experiments,\footnote{T2K reconstructs
the neutrino energy from the outgoing muon assuming quasi-elastic
kinematics, NOvA and MINOS add the muon energy to a calorimetric
measurement of the hadronic system, and IceCube/DeepCore and ORCA
reconstruct both energy and zenith angle from the Cherenkov light
collected by sparse photosensor arrays.  Each technique is therefore
sensitive to different aspects of the interaction model
(\textit{e.g.}, multinucleon events, pion absorption, or undetected
neutrons) and of the detector response.} such biases need not have the
same size or sign, and may contribute to the spread of best-fit points
noted above.

Finally we comment on the statistical interpretation of the
$\Delta\chi^2_\IOmNO$ values.  The data considered in this
section can be well-described by the effective mass-squared
differences $\Dmq_{ee}$ and $\Dmq_{\mu\mu}$ identified
in~\cite{Nunokawa:2005nx}.  Let us denote the corresponding
uncertainties by $\sigma_{ee}$ and $\sigma_{\mu\mu}$.  As derived in
appendix~\ref{sec:T_acc}, the expectation value of the test statistic
$T = \Delta\chi^2_\IOmNO$ is given by
\begin{equation}\label{eq:T0_acc_rea}
  T_0 = \pm 4 \frac{\left(|\Dmq_{ee}| -
    |\Dmq_{\mu\mu}|\right)^2}{\sigma_{ee}^2 + \sigma_{\mu\mu}^2} \,,
\end{equation}
where $\Dmq_{ee}$ and $\Dmq_{\mu\mu}$ are evaluated at the true values
of the oscillation parameters and the $+(-)$ sign applies for NO (IO).
Following~\cite{Blennow:2013oma}, in the Gaussian approximation $T$
will be normally distributed with mean $T_0$ and standard deviation
$2\sqrt{|T_0|}$, see appendix.

\begin{figure}[t]\centering
  \includegraphics[width=\textwidth]{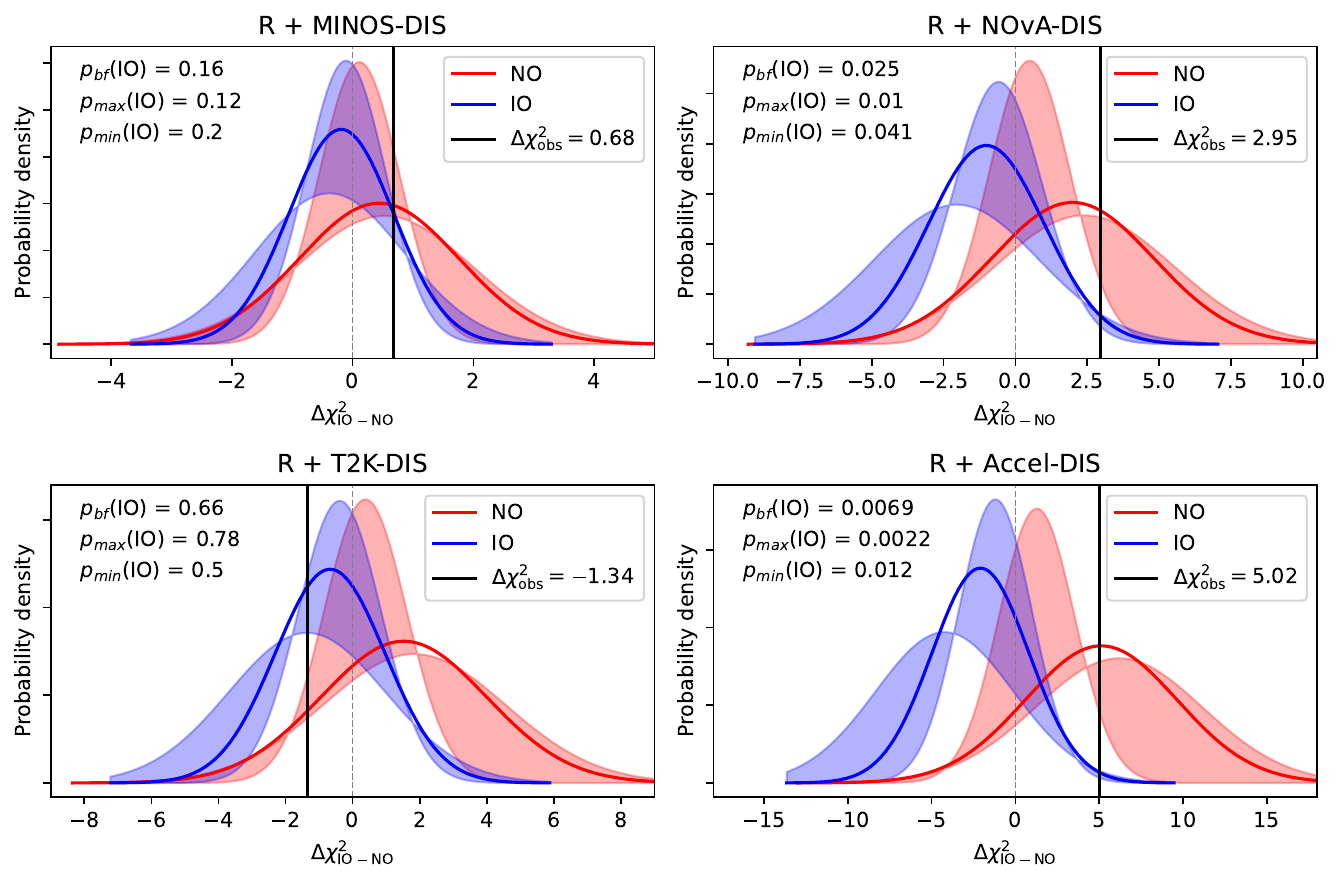}
  \caption{Expected distributions of the test statistic $T =
    \Delta\chi^2_\IOmNO$ for MINOS, NOvA, T2K disappearance data
    and their combination in synergy with reactor data.  The red and
    blue solid curves show the distribution at the global best fit
    points for NO and IO ordering respectively.  The curves delimiting
    the shaded regions delimit the $2\sigma$ allowed range (see text
    for details).  The black vertical line indicates the observed
    value, and in each panel we quote the $p$ value of IO for the
    best-fit and the $2\sigma$ maximal and minimum distributions.}
  \label{fig:eemm-acc}
\end{figure}

In fig.~\ref{fig:eemm-acc} we show the corresponding distributions for
the accelerator experiments combined with JUNO+Daya Bay reactor data.
The solid curves correspond to $T_0$ evaluated at global best fit
points for NO and IO.  According to~\cite{Nunokawa:2005nx} we have
\begin{equation}
  |\Dmq_{ee}| - |\Dmq_{\mu\mu}| = \pm R \, \Dmq_{21} \,,
  \qquad R \equiv
  \cos 2\theta_{12} - \sin\theta_{13} \sin 2\theta_{12} \tan\theta_{23} \cos\dCP \,,
  \label{eq:del_ee_mm}
\end{equation}
which is independent of $\Dmq_{3\ell}$.  We have projected the global
fit onto the parameter combination $R$ to determine its best fit value
and allowed range at $2\sigma$:
\begin{equation}
  \begin{split}
    R &= 0.50 \quad [0.25,0.55] \quad \text{(NO)}\\
    R &= 0.33 \quad [0.25,0.47] \quad \text{(IO)}
  \end{split} \,.
  \label{eq:rangeR}
\end{equation}
The large uncertainty is mostly dominated by the poorly constrained
combination $\tan\theta_{23}\cos\dCP$, with a highly asymmetric
allowed range for NO.\footnote{The uncertainty due to $\Dmq_{21}$ in
Eq.~\eqref{eq:del_ee_mm} is negligible compared to the one from $R$.
The result quoted in Eq.~\eqref{eq:rangeR} is from our global fit with
ATM-IC23; the results for the fit with ATM-tables are very similar.}
The shaded regions in fig.~\ref{fig:eemm-acc} indicate the spread in
the expected distributions for assumed true values within the
$2\sigma$ range in Eq.~\eqref{eq:rangeR}.  The distributions for NO or
IO can be compared to the observed values indicated by a black
vertical line in the figures.  In all panels the observed value is in
very good agreement with the distribution expected for NO (including
for T2K, which actually finds a negative value of $T$, indicating
preference for IO).  The inset in each panel gives the $p$-values for
IO (\textit{i.e.}, the probability to observe a value of $T \ge
T_\text{obs}$ under the IO hypothesis) for the best fit distribution,
as well as the ones corresponding to the $2\sigma$ extreme values.  We
note that the large spread allowed for $R$ (dominated by $\theta_{23}$
and $\dCP$) leads to a sizable ambiguity to evaluate the $p$-value
(see also \cite{Cerrone:2026clj} for a related discussion).  For
instance for the combined accelerator+reactor analysis shown in the
bottom-right panel of fig.~\ref{fig:eemm-acc} the $p$-value for IO
ranges from 0.22\% (3.1$\sigma$) to 1.2\% ($2.5\sigma$).  This is to
be compared with the \emph{naive} $2.2\sigma$ CL obtained from
$\sqrt{\chi^2_\IOmNO}$ in Eq.~\eqref{eq:dchi2morlbl}.

\subsection{The contribution of atmospheric neutrinos}
\label{sec:atm}

We move now to the discussion of atmospheric neutrinos.  Their
sensitivity to the MO emerges from two physical effects.  First,
atmospheric neutrinos are affected by the matter effect in the Earth,
which offers direct sensitivity to the MO, although the effect is more
convoluted than for beam experiments, as atmospheric neutrino
detectors cannot distinguish neutrinos and anti-neutrinos on an
event-by-event basis and the event samples emerge from a superposition
of various flux components.  In what follows we refer to this as their
\emph{intrinsic} MO sensitivity.  Second, the determination of
$|\Dmq_{3\ell}|$ in atmospheric neutrinos is mostly driven by the
$\nu_\mu$-disappearance channel.  This offers MO sensitivity through
the $ee/\mu\mu$-synergy effect by comparing the $|\Dmq_{3\ell}|$
determinations from reactors and atmospheric neutrinos
\cite{Blennow:2013vta}.  While the effect is similar to the
reactor-accelerator complementarity~\cite{Nunokawa:2005nx} quantified
in the previous section, the detailed parameter dependence is slightly
different, as atmospheric neutrino data cannot be fully captured by
the same effective $\Dmq_{\mu\mu}$ as accelerator data, due to the
impact of the matter effect on the effective oscillation frequency,
see also \cite{Cerrone:2026clj}.  For two recent phenomenological
analyses of atmospheric neutrino data see Refs.~\cite{Eller:2026urd,
  Jin:2026ejo}.

\begin{figure}[t]\centering
  \includegraphics[width=\textwidth]{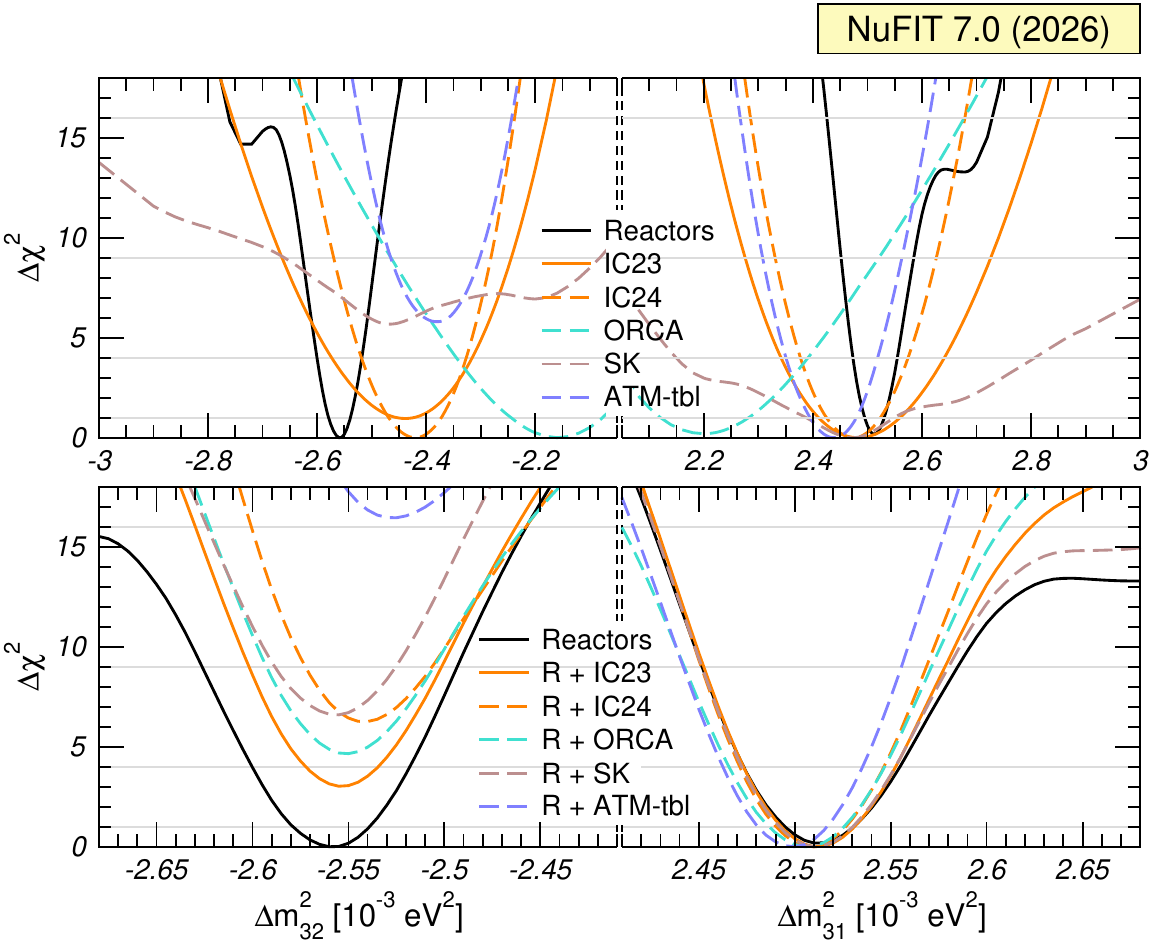}
  \caption{$\Delta\chi^2$ profiles as a function of $\Dmq_{3\ell}$ for
    different data sets and combinations as labeled in the figures,
    focusing on atmospheric neutrino data.  In the curves where the
    reactors $R$ are not included in the combination we have fixed
    $\sin^2\theta_{13}=0.0224$ as well as the solar parameters and
    minimized with respect to $\theta_{23}$ and $\dCP$.  When the
    reactors are included $\theta_{13}$ is also marginalized.
    $\Delta\chi^2$ is shown with respect to the global best-fit point
    (IO or NO) for each curve.  Note the different scales for upper
    and lower panels.}
  \label{fig:chisq-dma-ATM}
\end{figure}

\begin{table}[t]\centering
  \begin{tabular}{|l|ccc|ccc|ccc|}
    \hline & \multicolumn{3}{|c|}{$\Delta\chi^2_\IOmNO$} &
    \multicolumn{3}{|c|}{PG (NO)} & \multicolumn{3}{|c|}{PG (IO)}
    \\
    Sample & \small intrinsic & \small synergy & \small Total &
    $\chi^2_\text{PG}$ & $p$-val & \#$\sigma$ & $\chi^2_\text{PG}$ &
    $p$-val & \#$\sigma$
    \\
    \hline
    IC23 & 1 & 2.0 & 3.0 & 0.12 & 0.73
    & 0.3$\sigma$ & 2.29 & 0.13 & 2$\sigma$
    \\
    IC24 & 0 & 6.2 & 6.2 &
    0.5 & 0.47 & 0.7$\sigma$ & 6.8 & 0.009 & 2.6$\sigma$
    \\
    ORCA &
    $-0.2$ & 4.9 & 4.7 & 8.3 & 0.0039 & 2.9$\sigma$ & 13.3 & 0.00027 &
    3.6$\sigma$
    \\
    SK-atmos & 5.7 & 0.9 & 6.6 & 0.3 & 0.57 & 0.6$\sigma$ &
    1.4 & 0.24 & 1.2$\sigma$
    \\
    ATM tables & 5.8 & 10.7 & 16.5& 2.7 &
    0.098 & 1.7$\sigma$ & 13.4 & 0.00025 & 3.7$\sigma$
    \\
    \hline
  \end{tabular}
  \caption{$\Delta\chi^2_\IOmNO$ from atmospheric neutrino
    samples on their own (2nd column), the contribution of the
    $ee/\mu\mu$-synergy effect when combined with reactors (3rd
    column), and the full combination with reactor data (4th column).
    In the right part of the table we show the PG consistency test of
    the ATM samples with reactor data for NO and IO, providing the
    value of the PG statistic, the corresponding $p$-value (1~dof) and
    number of standard deviations.  The last row corresponds to our
    ATM tables samples combined (\textit{i.e.}, IC24+ORCA+SK-atmos).
    The IC24 $\Delta\chi^2$ table is provided for NO and IO separately
    and has $\Delta\chi^2_\IOmNO = 0$ by construction.}
  \label{tab:Dchisq-atm}
\end{table}

The upper panel of Fig.~\ref{fig:chisq-dma-ATM} shows the
determination of $\Dmq_{3\ell}$ from the various atmospheric neutrino
samples.  The difference between the minima in the left and right
panels shows the intrinsic sensitivity to the MO associated with the
matter effects, also displayed in the 2nd column of
Tab.~\ref{tab:Dchisq-atm}.  We see that the only experiment with
relevant sensitivity is Super-Kamiokande, with a
$\Delta\chi^2_\IOmNO = 5.7$ preference for NO.  We note,
however, that for the $\chi^2$ table for IC24 provided by the
collaboration a MO offset has been subtracted, and therefore no
information on the intrinsic MO discrimination is available for IC24.

The lower panels of Fig.~\ref{fig:chisq-dma-ATM} and the 4th column of
Tab.~\ref{tab:Dchisq-atm} show the combined ATM-reactor analysis.  In
the 3rd column of the table, we have isolated the $ee/\mu\mu$-synergy
effect by subtracting the value in the 2nd column from the one in the
4th column.  This procedure is exact for individual experiments but
only approximate for the combined values in the last row due to
possible correlation effects within the ATM combination.  From these
numbers, we see that both IC24 and ORCA have a sizable
$ee/\mu\mu$-synergy effect, while it is negligible for SK.  As
illustrated also in Fig.~\ref{fig:MO-contour}, after including reactor
data both the IC23 and, especially, the IC24 best-fit points for
$|\Dmq_{3\ell}|$ are shifted towards smaller values, favouring NO, and
they achieve a precision comparable to that of accelerator data.  ORCA
is not shown in Fig.~\ref{fig:MO-contour}, as its best fit point has a
large shift far outside the plot range (compare
Figs.~\ref{fig:MO-contour} and~\ref{fig:chisq-dma-ATM}).  The synergy
effect is also visible in the rightmost columns of
Tab.~\ref{tab:Dchisq-atm}, that show the PG value that tests the
consistency among atmospheric samples and reactor data.  This test
shows a clearly clearly better consistency for NO, with a tension in
IO between 2$\sigma$ and 3.7$\sigma$.

For the combined ATM tables samples, the $ee/\mu\mu$-synergy effect
amounts to 10.7 units in $\chi^2$ (dominated by IC24 and ORCA), which
combined with the intrinsic $\Delta\chi^2 = 5.8$ shift from SK leads
to a total preference for NO of (see also~\cite{Eller:2026urd,
  Jin:2026ejo}):
\begin{equation}
  \Delta\chi^2_\IOmNO = 16.5 \qquad\text{(Reactor + ATM tables)}
  \,.
\end{equation}
Compared to the result from the reactor-accelerator combination of
$\Delta\chi^2_\IOmNO = 2.1$ in Eq.~\eqref{eq:MO-Acc-Rea}, we
conclude that the preference for NO emerging in the global fit is
mostly driven by the atmospheric-reactor complementarity and the SK
intrinsic matter effect sensitivity.  Interestingly, the reactor + ATM
tables analysis gives even a slightly higher
$\Delta\chi^2_\IOmNO$ than the combined global fit (16.5 versus
14.2), indicating a non-trivial interplay with accelerator data.

We add two comments to this result.  First, the $\chi^2$ table for
Super-Kamiokande is based on the SK I-V
sample~\cite{Super-Kamiokande:2023ahc, SKatm:data2024}.  Recently, at
Neutrino 2026, a preliminary updated analysis of SK I-VI has been
presented~\cite{SK:nu26}, consisting of 8.8\% more statistics as well
as a number of analysis improvements targeted at enhancing the MO
discrimination.  The updated analysis leads to a reduced preference
for NO, with $\Delta\chi^2_\IOmNO = 3.69$~\cite{SK:nu26}
(instead of the 5.69 of the table adopted here).  This might be a
manifestation of the fluctuation in the SK I-V sample that leads to a
stronger preference for NO than that expected from the sensitivity of
the data~\cite{Super-Kamiokande:2023ahc}.  While the new results are
interesting and relevant given the conclusions above, no
$\chi^2$-table has been published yet for the updated preliminary
analysis.  Needless to say, once it is available we will include it in
our results.  As of now, we can only carry out a rough estimation:
given the new results, we can expect that all
$\Delta\chi^2_\IOmNO$ results involving the SK I-V table would
be reduced by about 2 units once the SK I-VI analysis becomes
available.

Second, a significant part of the NO preference comes from ORCA,
despite having a comparably large uncertainty in the $|\Dmq_{3\ell}|$
determination, because its best-fit point sits at significantly
smaller values of $|\Dmq_{3\ell}|$ compared to the other samples, see
Fig.~\ref{fig:chisq-dma-ATM}.  The tension with reactor data is
quantified in the PG analysis shown in the right part of
Tab.~\ref{tab:Dchisq-atm}, indicating a tension between ORCA and
reactor data at the level of $3.6\sigma$ in IO, but also of
$2.9\sigma$ in NO.  Hence, ORCA data is in tension with reactor data
in both orderings.  Consequently, if the low value of $|\Dmq_{3\ell}|$
in ORCA turns out to be a statistical fluctuation, the preference for
NO may get notably reduced in the future.

\subsection{The resulting mass ordering determination}
\label{sec:mo-summary}

We now summarize the discussion of the previous subsections and
present the global status of the mass ordering.  In the combined
global analyses we find preference for NO with
\begin{align}
  \begin{split}
    \Delta\chi^2_\IOmNO &= 5.0 \qquad (\text{w ATM-IC23}) \,,
    \\
    \Delta\chi^2_\IOmNO &= 14.2 \qquad (\text{w ATM-tables}) \,.
  \end{split} \label{eq:diffMO}
\end{align}
As clear from the above discussions, this preference for NO is
dominated by two effects: the complementarity of atmospheric data and
JUNO in the determination of $|\Dmq_{3\ell}|$ and the intrinsic
preference of SK-atmos data for NO.  A global fit without any
atmospheric data would give (see Eq.~\eqref{eq:MO-Acc-Rea})
\begin{align}
  \Delta\chi^2_\IOmNO &= 2.1 \qquad (\text{no ATM}) \,,
\end{align}
with no significant preference for any ordering.

In order to study the contributions of the various data samples to the
results in Eq.~\eqref{eq:diffMO}, we split the total $\chi^2$
difference in the following way:
\begin{align}
  \Delta\chi^2_\IOmNO
  &= \chi^2_\text{IO,min} - \chi^2_\text{NO,min} = \sum_S \Delta\chi^2_{S,\IOmNO}
\end{align}
where
\begin{align}\label{eq:defD_S}
  \Delta\chi^2_{S,\IOmNO} \equiv
  \chi^2_S(\widehat{\bm{\theta}}_\text{IO}) -
  \chi^2_S(\widehat{\bm{\theta}}_\text{NO}) \,,
\end{align}
and $\widehat{\bm{\theta}}_\text{IO}, \,
\widehat{\bm{\theta}}_\text{NO}$ denote the parameter values at the
\emph{global} best fit points for IO and NO, respectively, and $S$
labels the different data sets.  Note that the
$\Delta\chi^2_{S,\IOmNO}$ defined in that way can be positive or
negative, indicating preference for NO or IO, respectively, of the
data set $S$ when evaluated at the global best fit points.  Since the
total $\Delta\chi^2_\IOmNO$ is just a plain sum of the
individual terms, the $\Delta\chi^2_{S,\IOmNO}$ can be trivially
grouped into classes of experiments.  We stress that
$\Delta\chi^2_{S,\IOmNO}$ does not necessarily display the
preference of the data set alone, but the preference of the set $S$
within the global fit of all data.

\begin{figure}[t]\centering
  \includegraphics[width=\textwidth]{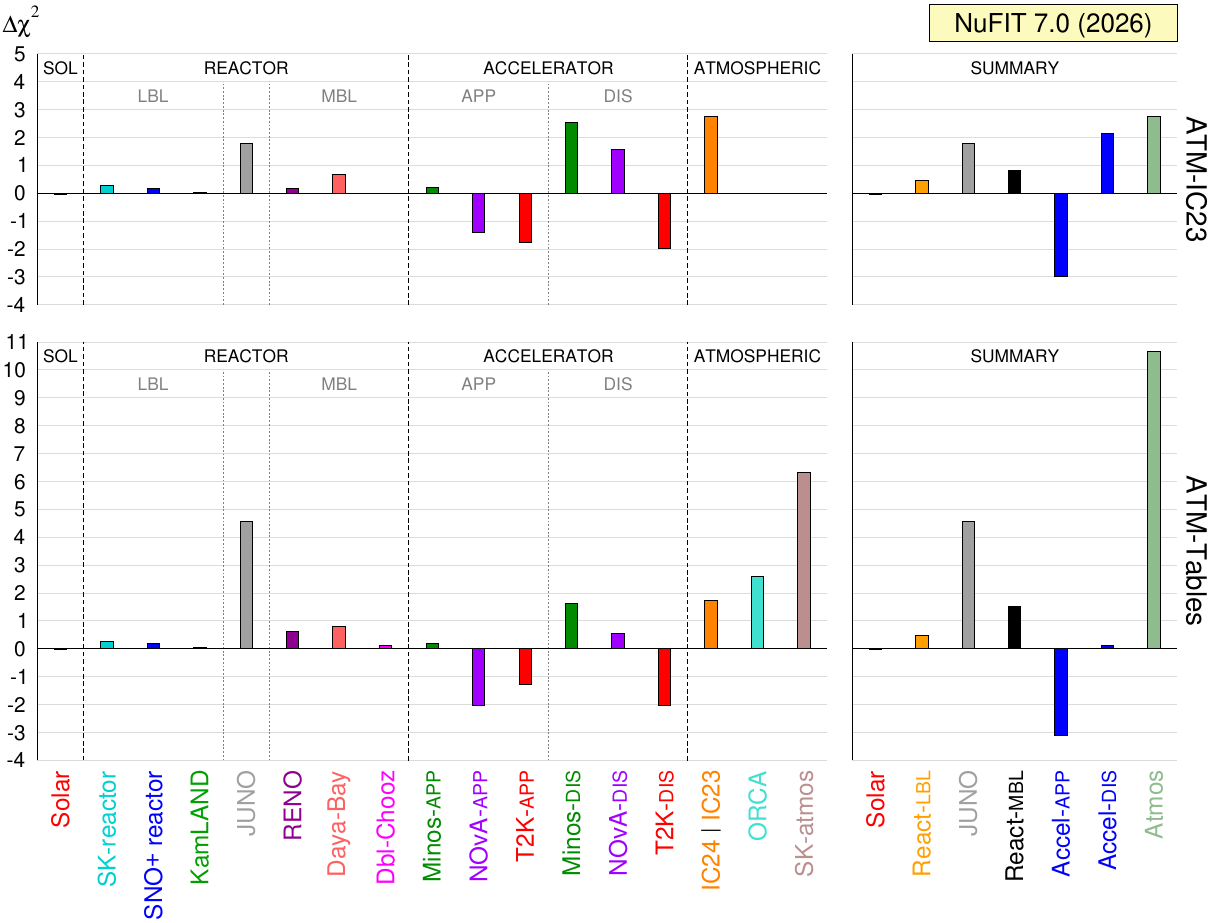}
  \caption{Contribution to the MO discrimination of the different data
    sets, $\Delta\chi^2_{S,\IOmNO}$ defined in
    Eq.~\eqref{eq:defD_S}, with positive (negative) sign corresponding
    to disfavouring IO (NO).  The upper (lower) panel corresponds to
    the fit with ATM-IC23 (with ATM-tables).  In the right part
    denoted ``Summary'', experiments are grouped into classes.  The
    individual bars in the left part of the figures, as well as in the
    summary part, both sum up to the global MO discrimination given in
    Eq.~\eqref{eq:diffMO}, \textit{i.e.}, 5.0 and 14.2 for the upper
    and lower panel, respectively.}
  \label{fig:histo-diff}
\end{figure}

The individual $\Delta\chi^2_{S,\IOmNO}$ are shown in
Fig.~\ref{fig:histo-diff} for our two versions of the global fit.
Several trends identified in the previous discussions are visible in
the figures.  First of all, for the fit with ATM-IC23, any individual
experiment contributes to $\Delta\chi^2_{S,\IOmNO}$ by less than 3
units.  Indeed, among the different combinations that we carry out,
the largest contribution is negative and corresponds to the preference
for IO from accelerator appearance data driven by the T2K-NOvA tension
in NO.  The slight preference for NO in the global analysis is shared
mostly between accelerator disappearance, IC23 and JUNO, with a minor
contribution from the remaining reactor experiments.  For the fit with
ATM-tables, the major contribution to the NO preference comes from
atmospheric data, with $\Delta\chi^2_{\text{Atmos,\IOmNO}} \approx
10.6$ and $\Delta\chi^2_{\text{JUNO,\IOmNO}} \approx 4.6$ (see
discussion in Sec.~\ref{sec:atm}), with again a subleading
contribution from MBL and LBL reactors.  Regarding accelerator
disappearance data, for both analyses we notice the preference of T2K
for IO, whereas MINOS and NOvA push towards NO (see the discussion in
Sec.~\ref{sec:reaclbl}).  In the fit with ATM-tables, these trends
nearly cancel, leading to a negligible net effect for
accelerator-disappearance in the global analysis.

Given the striking dominance of atmospheric data in the analysis with
ATM-tables, we reiterate the comments from last two paragraphs of
section~\ref{sec:atm}, related to the updated SK I-VI
analysis~\cite{SK:nu26}, which leads to reduced preference for NO of
about 2 units compared to the analysis included in our global fit, as
well as the significant tension of ORCA data in both orderings.
Further discussion of possible tensions in the global fit are provided
in appendix~\ref{sec:PGglobal}.

\section{Projections on neutrino mass scale observables}
\label{sec:absmass}

\begin{figure}[t]\centering
  \includegraphics[width=\textwidth]{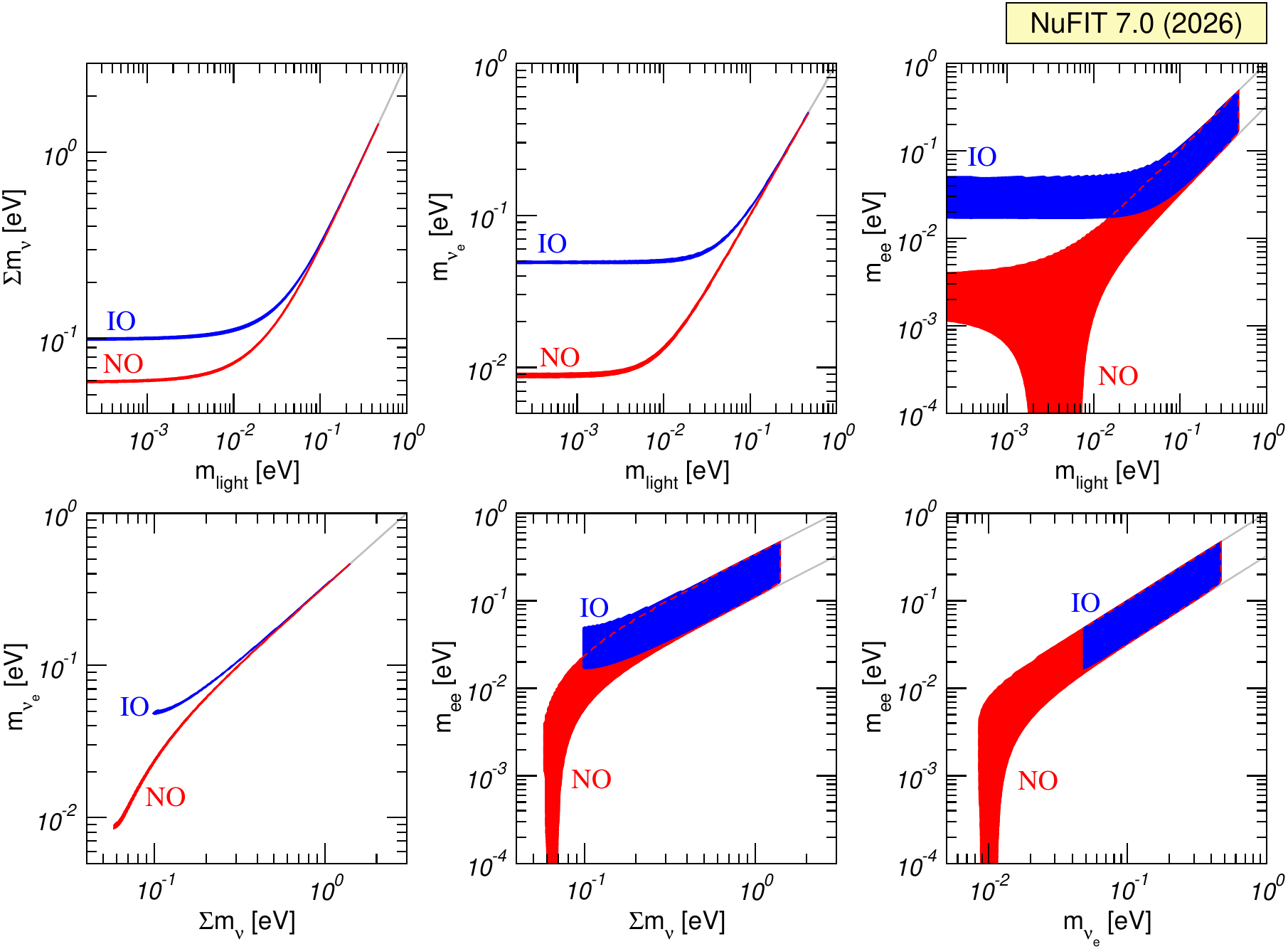}
  \caption{Upper: 95\% CL allowed ranges of the three probes of the
    absolute neutrino mass $\SumNu$, $m_{\nu_e}$, $m_{ee}$ as a
    function of the mass of the lightest neutrino obtained from
    projecting the results of the global analysis of oscillation data.
    The regions are defined with respect to the minimum for each
    ordering.  Lower: Corresponding 95\% CL allowed regions (for 2
    dof) in the planes ($m_{\nu_e}$, $\SumNu$), ($m_{ee}$, $\SumNu$),
    and ($m_{\nu_e}$, $m_{ee}$).}
  \label{fig:mass}
\end{figure}

Neutrino oscillations either in vacuum or matter can only provide
meaningful information on mass-squared differences $\Dmq_{ij}$ which
determine the oscillation phases, and the mixing angles which
determine their amplitudes.  Therefore they imply a \emph{lower} bound
on the heaviest state involved in the oscillation
$m_i\geq\sqrt{|\Dmq_{ij}|}$ or $m_j\geq\sqrt{|\Dmq_{ij}|}$.  But they
cannot set an \emph{upper bound}.  So, in what respects the results
from oscillations, the neutrino spectrum could be approximately
degenerate with all $m_k\gg \sqrt{\text{Max}|\Dmq_{ij}|}$.  In
addition, oscillations do not tell us whether neutrinos are Dirac or
Majorana particles.

Information on the neutrino mass scale is provided independently by
other types of experiments, of which the most sensitive probes are:
\begin{itemize}
\item Fits to the end-point of the $e^-$ spectrum in tritium beta
  decay, $\Nuc{3}{H} \to \Nuc{3}{He} + e^- + \bar\nu_e$.  They provide
  the only model-independent information on the neutrino masses as
  they only rely on energy-momentum conservation.  Under the
  assumption that neutrino masses are lighter than the fitted energy
  range, the spectral distortion induced by a neutrino mass can be
  described in terms of a single parameter, which for unitary mixing
  reads
  \begin{equation}
    \label{eq:mbeta}
    m_{\nu_e} ^2 = \sum_i m_i^2 |U_{ei}|^2 \,.
  \end{equation}
  The most precise result on the kinematic search for neutrino mass in
  tritium decay is from KATRIN~\cite{KATRIN:2024cdt} which sets an upper
  limit
  \begin{equation}
    m_{\nu_e}<0.45~\text{eV}\, ,
    \label{eq:katrin}
  \end{equation}
  at 90\% CL.

\item Neutrinoless double beta decay $(A,Z) \to (A,Z+2) + e^- + e^-$.
  It provides information on the neutrino mass scale under two
  assumptions.  First, that neutrinos are Majorana fermions.  Second,
  that the neutrino-mass operator is the dominant source of lepton
  number violation.  Under those assumptions, the decay half-life is
  predicted to be:
  \begin{equation}
    \label{eq:0nubbrate}
    (T^{0\nu}_{1/2})^{-1} = G^{0\nu} \left| M^{0\nu} \right|^2 \left(
    \frac{m_{ee}}{m_e} \right)^2\, ,
  \end{equation}
  where $ G^{0\nu}$ is the phase space integral taking into account the
  final atomic state, $|M^{0\nu}|$ is the nuclear matrix element of
  the transition, and $m_{ee}$ is the \emph{effective Majorana mass of
  $\nu_e$}:
  \begin{equation}
    m_{ee} = \Big| \sum_i m_i\, U_{ei}^2 \Big| \,.
  \end{equation}
  Currently the strongest bound on $0\nu\beta\beta$ decay lifetimes
  come for xenon (germanium) from
  KamLAND-Zen~\cite{KamLAND-Zen:2024eml} (GERDA~\cite{GERDA:2020xhi})
  with $T^{0\nu}_{1/2} > 3.8\times 10^{26}$ yr ($T^{0\nu}_{1/2} >
  1.8\times 10^{26}$ yr) at 90\% CL.  Using a variety of nuclear
  matrix element calculations, the corresponding upper bounds on the
  effective Majorana mass are $m_{ee} < 28$--$122~\text{meV}$ ($m_{ee}
  < 79$--$180~\text{meV}$).

\item Precision cosmological observables.  Within a given cosmological
  model, neutrino masses have well-defined effects on these
  observables.  In general, cosmological data mostly give information
  on the sum of neutrino masses, $\SumNu$, while having very little to
  say on their mixing structure, Dirac or Majorana nature, or the MO.
  The implied bounds on $\SumNu$ depend on the assumptions of the
  cosmological model and on the data sets combined.  Generically, the
  bounds are becoming increasingly strong and in increasing tension
  with the lower bounds implied by 3$\nu$ oscillations.  See
  Ref.~\cite{ParticleDataGroup:2026mpi} for an updated review.
\end{itemize}

The results from the 3$\nu$ fits here presented allow for
statistically meaningful predictions of $m_{\nu_e}$ and $\SumNu$ as a
function of a single mass scale ---for example the mass of the
lightest neutrino, $m_0$--- plus the unknown Majorana phases for
$m_{ee}$:
\begin{align}
  m_{\nu_e} & = \sqrt{m_1^2 \, c_{13}^2 c_{12}^2 + m_2^2 \, c_{13}^2
    s_{12}^2 + m_3^2 \, s_{13}^2} \,,
  \\
  m_{ee} &= \left| m_1 \,
  c_{13}^2 c_{12}^2 \, e^{2i(\alpha_1 - \dCP)} + m_2 \, c_{13}^2
  s_{12}^2 \, e^{2i(\alpha_2 - \dCP)} + m_3 \, s_{13}^2 \right| \,,
  \\
  \SumNu &= m_1 + m_2 + m_3 \,,
  \\
  \text{with~} &\left\{
  \begin{aligned}
    &\text{NO}: & m_1 &= m_0 \,, &\enspace m_2 &= \sqrt{m_0^2 +
      \Dmq_{21}} \,, &\enspace m_3 &= \sqrt{m_0^2 + \Dmq_{3\ell}} \,,
    \\
    &\text{IO}: & m_3 &= m_0 \, &\enspace m_2 &= \sqrt{m_0^2 -
      \Dmq_{3\ell}} \,, &\enspace m_1 &= \sqrt{m_0^2 - \Dmq_{3\ell} -
      \Dmq_{21}} \,,
  \end{aligned}\right.
\end{align}
We show in the upper panels in Fig.~\ref{fig:mass} the 95\% CL allowed
ranges for these three probes obtained from the projection of the
results of the NuFIT~7.0 global oscillation analysis as a function of
$m_0$.  The larger width of the regions for the $m_{ee}$ predictions
is due to the unknown Majorana phases.  In addition we show in the
lower panels of the figure the correlated predictions between each
pair of these observables obtained by substituting $m_0$ from one of
the probes in the expression of the other.

In this realm, the upper bound from KATRIN~\eqref{eq:katrin} implies
also an upper bound on $m_{ee}$ and $\SumNu$.  To include this
information in the predictions from the global 3$\nu$ analysis we
build a simple $\chi^2$ function with their quoted result $m_{\nu_e}^2
= -0.14^{+0.13}_{-0.15}$~eV implicitly assuming Gaussianity,
applicability of Wilks' theorem, and quadratic systematics.  Under
those the void regions shown in Fig.~\ref{fig:mass} are excluded.
Altogether the analysis results in the finite 95\% CL ranges for the
three probes for each ordering:
\begin{align}
  0.00086~\text{eV} \leq m_{\nu_e} \leq 0.4~\text{eV}
  &\enspace\text{for NO}, &\quad 0.048~\text{eV} \leq m_{\nu_e} \leq
  0.4~\text{eV} &\enspace\text{for IO},
  \\[2mm]
  0.058~\text{eV} \leq
  \SumNu \leq 1.2~\text{eV} & \enspace\text{for NO}, &\quad
  0.099~\text{eV} \leq \SumNu \leq 1.2~\text{eV} & \enspace\text{for
    IO}
\end{align}
for either Dirac or Majorana neutrinos.  In addition for Majorana
neutrinos
\begin{equation}
  0 \leq m_{ee} \leq 0.40~\text{eV}
  \enspace\text{for NO} \,, \qquad 0.017~\text{eV} \leq m_{ee} \leq
  0.40~\text{eV}
  \enspace\text{for IO}.
\end{equation}

\section{Summary}
\label{sec:conclu}

We have presented an updated global analysis of neutrino oscillation
data as of December 2026, NuFIT~7.0, including all results listed in
Appendix~\ref{sec:appendix-data26}.  The results are given for two
variants of the global analysis, that we denote as ``with ATM-IC23''
and ``with ATM-tables'', differing in the atmospheric samples included
and their treatment.  The analysis with ATM-IC23 contains all the data
for which there is enough available information to perform an
independent fit; for atmospheric neutrinos these are the results of
8-year IceCube/DeepCore data.  The analysis with ATM-tables includes
$\chi^2$ data tables provided by the IceCube collaboration for the 9.3
year results, by the Super-Kamiokande collaboration for the I-V
phases, and by the KM3NeT collaboration for the ORCA 1.4 Mton-year
data; that we add to our own $\chi^2$ for all the non-atmospheric
experiments.  The corresponding determination of the parameters at
best fit and $1\sigma$ and $3\sigma$ ranges are given in
Table~\ref{tab:bfranges26}.  Our main results can be summarized as
\begin{itemize}
\item In either analysis $\theta_{12}$, $\theta_{13}$, $\Dmq_{21}$,
  and $|\Dmq_{3\ell}|$ are determined with a relative $3\sigma$
  precision of about 6.2\%, (7.1--7.6)\%, 5.7\%, (3.6--4.8)\%,
  respectively.  For $\theta_{12}$ and $\Dmq_{21}$ this represents
  about a factor 2 and 2.6 improvement with respect to NuFIT~6.0.
  This improvement is driven by the JUNO results.

\item For $\theta_{23}$ the precision at $3\sigma$ is still about 18\%
  with no clear determination of non-maximality or octant.  These
  results depends on the ordering, as a consequence of the tensions
  among different accelerator experiments (in particular MINOS).  In
  the global analysis, no significant deviation from maximal mixing
  nor octant discrimination is found for NO.  For IO, in turn, the
  best fit is in the second octant (around $\theta_{23}\approx
  48^\circ$), with the lower octant disfavoured by 3 (2.5) units in
  $\chi^2$ for the analysis with ATM-IC23 (with ATM-tables).

\item The determination of the leptonic CP phase $\dCP$ is still
  strongly dependent on the mass ordering.  In NO the best-fit point
  is very close to the CP-conserving value of $180^\circ$, which lies
  at $\Delta\chi^2 < 1$, and the analysis with ATM-IC23 (with
  ATM-tables) only excludes $48^\circ\leq \dCP\leq 117^\circ$
  ($5^\circ\leq \dCP\leq 127^\circ$) at $3\sigma$.  In IO, on the
  contrary, maximal CP violation around $\dCP\sim 270^\circ$ is
  favoured and CP conservation is disfavoured at more than
  3.8(4.4)$\sigma$.

\item We identify two tensions around or beyond 3$\sigma$ in the
  current analysis irrespective of the MO: (i) the tension between
  SK-reactor and JUNO (which is also a tension between SK-reactor and
  the global analysis) in the determination of $\Dmq_{21}$, and (ii)
  the tension between ORCA and RMBL+J in the determination
  $\Dmq_{3\ell}$ for either ordering.  The resolution of this last one
  will significantly impact the ORCA contribution to the MO
  determination.

\item Concerning the MO determination, our results in the global
  analysis show $\Delta\chi^2_\IOmNO=5.0 (14.2)$ for the
  analysis with ATM-IC23 (with ATM-tables).  We find that this result
  is the outcome of several tendencies in the data, some of which hold
  potential for variations with improved statistics/systematics.  In
  brief:
  \begin{itemize}
  \item The tension between T2K and NOvA in the NO still holds at
    about 2$\sigma$, and drives the favouring of IO with a
    $\Delta\chi^2_\IOmNO \approx -3.2$.

  \item The contribution to the ordering determination from the
    $ee/\mu\mu$-synergy between $\nu_\mu$ and $\bar\nu_\mu$
    disappearance in accelerators and $\bar\nu_e$ disappearance in
    reactors has different signs for T2K, which slightly favours IO;
    NOvA, which slightly favours NO; and MINOS, which by itself favors
    no ordering but contributes to favouring NO in the global analysis
    due to the $\theta_{23}$ tension with the other accelerator
    experiments in IO.  The resulting combination favours NO with
    $\Delta\chi^2_\IOmNO\approx 5$.  The CL of the IO
    disfavouring which can be assigned to this $\Delta\chi^2$ can
    range between 2.5 and 3.1 $\sigma$, mostly depending on the
    uncertainty of the true values of $\tan\theta_{23}\cos\dCP$.

  \item Without including atmospheric data $\Delta\chi^2_\IOmNO=2.1$.

  \item The ordering information in the global analysis is driven by
    the atmospheric data.  Neither IC23, IC24 nor ORCA provide
    significant information on the ordering by themselves.  They only
    contribute to the ordering determination when combined with the
    reactor results via the $ee/\mu\mu$-synergy effect.  Individually,
    their contribution via this effect to the
    $\Delta\chi^2_{S,\IOmNO}$ defined in Eq.~\eqref{eq:defD_S}
    is below 3 units (see Fig.~\ref{fig:histo-diff}).

  \item On the contrary, the SK-atmos table contributes a
    $\Delta\chi^2_{S,\IOmNO}=6.2$ mostly by itself via matter
    effects.  This may get reduced once the full results of the
    updated preliminary analysis of SK I-VI~\cite{SK:nu26} (which show
    a reduction of $\sim$ 2 units in their MO discrimination) become
    available.

  \item In what respects the $ee/\mu\mu$-synergy effect, we notice
    that the precision of each individual accelerator or atmospheric
    experiment on $|\Dmq_{3\ell}|$ ranges from 1\% to 4.5\%.  With the
    current precision in the determination of $\Dmq_{ee}$ at reactors,
    a shift on the exact position of the $|\Dmq_{3\ell}|$ best-fit
    point by 1\% to 3\% can flip the preference for the ordering (see
    Fig.~\ref{fig:MO-contour}).

    Since the result in the global analysis emerges from combining
    several experiments, systematics in each experiment have to be
    under control at the percent level for the result to be robust.
  \end{itemize}
\end{itemize}
We provide also updated ranges and correlations for the effective
parameters sensitive to the absolute neutrino mass from $\beta$-decay,
neutrinoless double-beta decay, and cosmology.  All results and
supplementary material such as additional figures and data tables are
provided at the NuFit webpage~\cite{nufit}.

\section*{Acknowledgments}

This project is funded by USA-NSF grant PHY-25104424.  It has also
received support from the European Union's Horizon Europe research and
innovation programme under the Marie Sk{\l}odowska-Curie Staff
Exchange grant agreement No 101086085 ``ASYMMETRY''.  It also receives
support from grants PID2022-\allowbreak 136224NB-\allowbreak C21,
PID2022-\allowbreak 142545NB-\allowbreak C21, PID2025-\allowbreak
171019NB-\allowbreak C21, PID2025-\allowbreak 171019NB-\allowbreak
C22, PID2024-\allowbreak 156016NB-\allowbreak I00, PID2025-\allowbreak
174203NB-\allowbreak I00, the Basque Government IT1628-22 grant, the
UPV/EHU EHU-N25/11 grant, ``Unit of Excellence Maria de Maeztu'' award
to the ICC-UB CEX2024-\allowbreak 001451-M, and R\&D\&I project
CEX2025-\allowbreak 001574-S ``Centro de Excelencia Severo Ochoa''
funded by MICIU/\allowbreak AEI/\allowbreak 10.13039/\allowbreak
501100011033.  Part of this work used the Solaris cluster, acquired
through the Basque Government IT1628-22 grant.  JPP is supported by
the National Natural Science Foundation of China (12425506 and
12375101) and the K.C.~Wong Education Foundation.  IMS was supported
by grant 1001110342 funded by MICIU/\allowbreak AEI/\allowbreak
10.13039/\allowbreak 501100011033 and by ESF+ and by grant
PID2025-\allowbreak 172338NB-\allowbreak I00 funded by
MICIU/\allowbreak AEI/\allowbreak 10.13039/\allowbreak 501100011033
and by ERDF,EU.

\appendix

\section{List of data used in the analysis}
\label{sec:appendix-data26}

Data sets which have been updated with respect to NuFIT~6.0 are marked
by the ``\NEW'' tag.

\subsection*{Solar experiments}

\begin{itemize}
\item \emph{External information}: Standard Solar
  Models~\cite{B23Fluxes}.

\item Chlorine total rate~\cite{Cleveland:1998nv}, 1 data point.

\item Gallex \& GNO total rates~\cite{Kaether:2010ag}, 2 data points.

\item SAGE total rate~\cite{Abdurashitov:2009tn}, 1 data point.

\item SK1 1496-day energy and zenith spectrum~\cite{Hosaka:2005um}, 44
  data points.

\item SK2 791-day energy and day/night spectrum~\cite{Cravens:2008aa},
  33 data points.

\item SK3 548-day energy and day/night spectrum~\cite{Abe:2010hy}, 42
  data points.

\item SK4 2970-day energy and day/night
  spectrum~\cite{Super-Kamiokande:2023jbt}, 46 data points.

\item SNO combined analysis~\cite{Aharmim:2011vm}, 7 data points.

\item Borexino Phase-I 741-day low-energy data~\cite{Bellini:2011rx},
  33 data points.

\item Borexino Phase-I 246-day high-energy data~\cite{Bellini:2008mr},
  6 data points.

\item Borexino Phase-II 1292-day low-energy
  data~\cite{Borexino:2017rsf}, 192 data points.

\item Borexino Phase-III 1432-day low-energy
  data~\cite{BOREXINO:2022abl}, 120 data points.
\end{itemize}

\subsection*{Atmospheric experiments}

\begin{itemize}
\item \emph{External information}: Atmospheric neutrino
  fluxes~\cite{Honda:2015fha}.

\item[\NEW] IC23 IceCube/DeepCore 8-year data
  (2011-2019)~\cite{IceCubeCollaboration:2023wtb}, 200 data points.

\item[$\circ$] IC24 IceCube/DeepCore 9.3-year data (2012-2021) $\chi^2$
  map~\cite{IceCube:2024xjj, IC:data2024} added to our global
  analysis.

\item[$\circ$] SK1-5 484.2 kiloton-year
  data~\cite{Super-Kamiokande:2023ahc}, $\chi^2$
  map~\cite{SKatm:data2024} added to our global analysis.

\item[$\rightarrow$] KM3NeT/ORCA 1.4 Mton-year
  data~\cite{deJongNeutrino2026}, $\chi^2$ map~\cite{ORCA_private}
  added to our global analysis.
\end{itemize}

\subsection*{Reactor experiments}

\begin{itemize}
\item[\NEW] \emph{External information}: Daya Bay reactor neutrino
  fluxes~\cite{DayaBay:2021dqj}.

\item KamLAND separate DS1, DS2, DS3 spectra~\cite{Gando:2013nba}, 69
  data points.

\item[\NEW] SNO+ 1.46 kiloton-year spectrum including both Dataset I
  \& II~\cite{SNO:2025chx}, 46 data points.

\item[\NEW] SK-Gd 411.52 live days~\cite{Super-Kamiokande:2026rrv},
  8 data points.

\item[\NEW] JUNO 207.2-day spectrum~\cite{JUNO:2026tap}, 156 data
  points.
  
\item Double-Chooz FD/ND spectral ratio, with 1276-day (FD), 587-day
  (ND) exposures~\cite{DoubleC:nu2020}, 26 data points.

\item[\NEW] Daya Bay full data release~\cite{DayaBay:2025zenodo}, 546
  data points.

\item[\NEW] Reno 3800-day FD/ND spectral ratio~\cite{RENO:2024msr}, 26
  data points.
\end{itemize}

\subsection*{Accelerator experiments}

\begin{itemize}
\item[\NEW] MINOS/MINOS+ $16.36\times 10^{20}$~pot
  $\nu_\mu$-disappearance data~\cite{MINOS:2017cae}, 145 data points.

\item MINOS $3.36\times 10^{20}$~pot $\bar\nu_\mu$-disappearance
  data~\cite{Adamson:2013whj}, 14 data points.

\item MINOS $10.6\times 10^{20}$~pot $\nu_e$-appearance
  data~\cite{Adamson:2013ue}, 5 data points.

\item MINOS $3.3\times 10^{20}$~pot $\bar\nu_e$-appearance
  data~\cite{Adamson:2013ue}, 5 data points.

\item[\NEW] T2K $21.4\times 10^{20}$ pot $\nu_\mu$-disappearance
  data~\cite{T2K:nu26}, 28 data points.

\item T2K $21.4\times 10^{20}$ pot $\nu_e$-appearance
  data~\cite{T2K:nu24}, 9 data points for the CCQE and 7 data points
  for the CC1$\pi$ samples.

\item T2K $16.3\times 10^{20}$ pot $\bar\nu_\mu$-disappearance
  data~\cite{T2K:2023mcm}, 19 data points.

\item T2K $16.3\times 10^{20}$ pot $\bar\nu_e$-appearance
  data~\cite{T2K:2023smv}, 9 data points.

\item NOvA $26.6\times 10^{20}$ pot $\nu_\mu$-disappearance
  data~\cite{NOvA:nu24}, 22 data points.

\item NOvA $26.6\times 10^{20}$ pot $\nu_e$-appearance
  data~\cite{NOvA:nu24}, 15 data points.

\item NOvA $12.5\times 10^{20}$ pot $\bar{\nu}_\mu$-disappearance
  data~\cite{NOvA:nu2020}, 76 data points.

\item NOvA $12.5\times 10^{20}$ pot $\bar{\nu}_e$-appearance
  data~\cite{NOvA:nu2020}, 13 data points.
\end{itemize}

\section{Details on our MINOS analysis}
\label{sec:MINOS}

Our MINOS/MINOS+ analysis combines all data samples except for the
last run of MINOS+.  For MINOS, which ran with the low-energy (LE)
configuration of the NuMI beam, we include data taken in the forward
horn current (FHC) mode, where the flux is dominated by neutrinos, and
in the reverse horn current (RHC) mode, where it is dominated by
antineutrinos, with a total exposure of $13.92\times 10^{20}$ protons
on target (POT).  We also include the MINOS $\nu_e$ appearance
searches in both beam modes.  For MINOS+, which ran with the
medium-energy (ME) configuration in neutrino mode, we include the data
from the first two runs, corresponding to $5.80\times 10^{20}$~POT.

For the RHC data and the LE appearance channel we use the
implementation already included in our previous global
analysis~\cite{Esteban:2024eli}.  For $\nu_\mu$ disappearance in both
the LE and ME configurations, we instead use the Monte Carlo
simulation and the covariance matrices provided with the MINOS/MINOS+
sterile neutrino search~\cite{MINOS:2017cae}, including both the
charged-current (CC) and neutral-current (NC) samples.

Although the NuMI beam in FHC mode is dominated by $\nu_\mu$, it also
contains $\bar\nu_\mu$, $\nu_e$ and $\bar\nu_e$ components.  These are
small, but strongly energy dependent.  In the LE configuration, the
$\bar\nu_\mu/\nu_\mu$ flux ratio is about $5\%$ at the peak of the
spectrum ($E\simeq 2$--$3$~GeV)~\cite{MINERvA:2016iqn}, where the
magnetic horns focus the parent mesons most efficiently.  It grows at
higher energies, reaching $\sim 40\%$ around 10~GeV, because the flux
there is dominated by high-energy, forward-going pions that are barely
deflected by the horns, so that positive and negative pions are not
separated.  The ratio also increases at energies below $\sim 1$~GeV,
where low-energy, wide-angle pions are poorly focused.  In the ME
configuration the wrong-sign contamination is smaller, with
$\bar\nu_\mu/\nu_\mu \simeq 1.5\%$ at the peak of the spectrum
($E\simeq 6$~GeV)~\cite{MINERvA:2022vmb}.

The sterile neutrino analysis of MINOS/MINOS+ includes, besides
$\nu_\mu$ disappearance, $\nu_e$ disappearance and $\nu_\mu\to\nu_e$
and $\nu_\mu\to\nu_\tau$ appearance, considering only the oscillation
of neutrinos.  We have extended it by adding the $\nu_e\to\nu_\mu$ and
$\nu_e\to\nu_\tau$ channels, obtained by rescaling the Monte Carlo
templates provided in Ref.~\cite{MINOS:2017cae} with the ratio of the
$\nu_e$ and $\nu_\mu$ fluxes.  We have also included the antineutrino
contamination of the beam by replacing, in each true-energy bin, the
oscillation probability by the average of the neutrino and
antineutrino probabilities, weighted by the ratio of their fluxes and
of their charged-current cross sections~\cite{MINOS:2009ugl,
  Ren:2016xgy}.  All oscillation probabilities are computed including
matter effects, assuming a constant matter density of $2.75$~g/cm$^3$
along the baseline.  The impact of these additions is very small.  The
new components represent only a few percent of the flux in the region
where oscillations take place, the $\nu_e\to\nu_{\mu,\tau}$
contributions are further suppressed by the oscillation probabilities,
and the $\nu_\mu$ and $\bar\nu_\mu$ survival probabilities are
identical in vacuum and differ only through matter effects, which are
small at the MINOS baseline.  As a result, the total $\chi^2$ changes
by less than $0.01$.

Finally, we note that an updated MINOS/MINOS+ analysis has recently
been presented at Neutrino 2026~\cite{Manek:2025yqz, MINOS:nu26}.
Compared to the analysis used here, it includes the full data set,
including the last run of MINOS+, for a total exposure of $23.76\times
10^{20}$~POT, but it is restricted to the $\nu_\mu$ and $\bar\nu_\mu$
CC disappearance channels, which are separated by the muon charge.  It
is based on a reanalysis of the full data sample that updates the beam
flux simulation, the neutrino interaction model, the energy
reconstruction and the treatment of systematic uncertainties.  The
flux, simulated with GEANT4 for the beamline geometry and FLUKA for
hadron production, is tuned to the near detector data.  The
interaction model includes 2p2h meson-exchange-current events and a
reweighting of the quasielastic and resonant pion-production
components.  The shower energy estimator is also improved.  Instead of
a simultaneous fit to the near and far detector spectra, the near
detector measurements are extrapolated to obtain a prediction at the
far detector, and the systematic uncertainties are described by four
nuisance parameters, corresponding to the relative normalization
($1.54\%$), the NC background, and the shower and track energy scales,
instead of a covariance matrix.  In addition, far detector events are
divided into five bins according to their energy resolution, so that
the best-reconstructed events are fitted separately, which improves
the sensitivity to both $\Dmq_{32}$ and $\sin^2\theta_{23}$.

The preliminary results of this analysis disfavour maximal mixing at
the 90\%~C.L., and at about $3\sigma$ once combined with reactor data.
Our implementation, based on the public data release, shows the same
trend.  Combined with reactors, it disfavours maximal mixing with
$\Delta\chi^2 > 4$, and the allowed range of $\Dmq_{32}$ agrees well
with the updated analysis.  The somewhat weaker rejection is expected,
given the smaller exposure and the absence of the analysis
improvements described above.

\section{Consistency tests}
\label{sec:PG}

\subsection{Accelerator experiment pairwise consistency under reactor constraint}
\label{sec:PGacc}

We provide here supplementary discussion of the pairwise consistency
of the MINOS, NOvA, and T2K experiments under the reactor prior on
$|\Dmq_{3\ell}|$.  In this case, the extended parameter
goodness-of-fit tests introduced in Ref.~\cite{Coloma:2026cyb} are
suitable tests.  For reference, we provide here a summary of the test
statistics introduced there.  We give the definitions of the
statistics for the case of two data sets $A$ and $B$.

The standard parameter goodness-of-fit (PG) test~\cite{Maltoni:2003cu}
is defined for statistically independent sets $A$ and $B$, described
by $\chi^2_A(\bm{\theta})$ and $\chi^2_B(\bm{\theta})$, each depending
on $p$ parameters $\bm{\theta}$:
\begin{align}
  \chi^2_\text{PG} &=
  \min_{\bm{\theta}}
  \left[
    \chi_A^2(\bm{\theta})
    +
    \chi_B^2(\bm{\theta})
    \right]
  - \chi^2_{A,\text{min}} - \chi^2_{B,\text{min}} \,,\label{eq:PG1}
\end{align}
where $\chi^2_{S,\text{min}} =
\min_{\bm{\theta}}\chi^2_S(\bm{\theta})$ for $S=A,B$.  Under the
``Gaussian approximation'', $\chi^2_\text{PG}$ will be distributed as
a $\chi^2$ with $p$ degrees-of-freedom~\cite{Maltoni:2003cu}.

Ref.~\cite{Coloma:2026cyb} generalizes this approach to the situation
where, in addition to the $p$ parameters $\bm{\theta}$, the model
depends also on $q$ nuisance parameters $\bm{\xi}$, which are
constrained by another independent data set called ``prior'',
described by $\Delta\chi^2_P(\bm{\xi})$, with $\min_{\bm{\xi}}
\Delta\chi^2_P(\bm{\xi}) = 0$.  We define the individual $\chi^2$
functions for the two data sets including the prior as
\begin{align}
  \chi^2_{AP}(\bm{\theta},\bm{\xi})
  &= \chi^2_A(\bm{\theta},\bm{\xi}) + \Delta\chi^2_P(\bm{\xi})\,,
  \label{eq:chisqAP}
  \\
  \chi^2_{BP}(\bm{\theta},\bm{\xi})
  &= \chi^2_B(\bm{\theta},\bm{\xi}) + \Delta\chi^2_P(\bm{\xi})\,.
  \label{eq:chisqBP}
\end{align}
They are not statistically independent, because they include the same
statistical fluctuations from the prior data set.  Therefore, a
straightforward application of the original PG test is not possible,
as it applies only for statistically independent data sets.

Ref.~\cite{Coloma:2026cyb} introduces three tests denoted by \PGst,
\PGpl, and \LRT.  The corresponding test statistics are defined in the
following way:
\begin{align}
  \cPGst &=
  \min_{\bm{\theta},\bm{\xi}}
  \left[
    \chi_A^2(\bm{\theta},\bm{\xi})
    +
    \chi_B^2(\bm{\theta},\bm{\xi})
    +
    \Delta\chi_P^2(\bm{\xi})
    \right]
  - \chi^2_{AP,\text{min}} - \chi^2_{BP,\text{min}} \,,
  \label{eq:PGst1}
  \\
  \cPGpl &=
  \Big[
    \chi_{AP}^2(\widehat{\bm{x}}_{ABP}) - \chi^2_{AP,\text{min}}
    \Big] + \Big[
    \chi_{BP}^2(\widehat{\bm{x}}_{ABP}) - \chi^2_{BP,\text{min}}
    \Big] \,,
  \label{eq:PGpl}
\end{align}
where $\bm{x} = ( \bm{\theta},\bm{\xi})$ and $\widehat{\bm{x}}_{ABP}$
denotes the best fit parameters from the combination of $A,B$ and the
prior $P$.  Each bracket of Eq.~\eqref{eq:PGpl} is non-negative and
therefore $\cPGpl \ge 0$ by construction, whereas $\cPGst$ is not
necessarily positive and can also assume negative values.  The test
statistic for \LRT\ is based on a standard likelihood-ratio test.  We
introduce as alternative hypothesis $H_1$ an extended model, where
each data set $A$ and $B$ has their own set of $p$ parameters
$\bm{\theta}_A$ and $\bm{\theta}_B$, respectively, but are still
linked by the common nuisance parameters $\bm{\xi}$.  The
null-hypothesis of joint parameters $H_0$: $\bm{\theta} =
\bm{\theta}_A =\bm{\theta}_B$ is then considered as a special point in
the parameter space of $H_1$.  Hence, the test becomes a standard
hypothesis test of two nested models, with
\begin{equation}\label{eq:LRT}
  \cLRT =
  \min_{\bm{\theta},\bm{\xi}}
  \left[
    \chi_A^2(\bm{\theta},\bm{\xi})
    +
    \chi_B^2(\bm{\theta},\bm{\xi})
    +
    \chi_P^2(\bm{\xi})
    \right] -
  \min_{\bm{\theta}_A,\bm{\theta}_B,\bm{\xi}}
  \left[
    \chi_A^2(\bm{\theta}_A,\bm{\xi})
    +
    \chi_B^2(\bm{\theta}_B,\bm{\xi})
    +
    \chi_P^2(\bm{\xi})
    \right]  \,.
\end{equation}

Under the Gaussian approximation, $\cPGst$ and $\cPGpl$ will be
distributed according to a so-called generalized chi-squared.
Ref.~\cite{Coloma:2026cyb} provides code to calculate the
corresponding $p$-values, which require as input covariance matrices
of the various data sets.  For our application we extract them
numerically at the corresponding best fit points.  In contrast, the
\LRT\ test corresponds to a standard likelihood-ratio test of nested
hypotheses.  Since the null hypothesis fixes $p$ parameters of the
$2p+q$ parameters of the alternative hypothesis, $\cLRT$ will be
distributed as a $\chi^2$ with $p$ degrees of freedom in the Gaussian
approximation.

As discussed in Ref.~\cite{Coloma:2026cyb}, $\cPGst$ and $\cPGpl$
differ just by a prior term.  This term appears only once in $\cPGst$
but twice in $\cPGpl$.  As a consequence, \PGpl\ gives somewhat more
weight to a tension appearing in the prior, whereas \PGst\ has more
weight on the ``data'' part of the combination.  The \LRT\ test is
``blind'' to tensions in the nuisance parameters $\bm{\xi}$ and is
exclusively sensitive to tensions in $\bm{\theta}$, see
Ref.~\cite{Coloma:2026cyb} for further discussions.

\begin{table}[t]\centering
  \begin{tabular}{|lr|cc|cc|cc|}
    \hline
    Combination & Ord.  & $\cPGst$ & $p$-val & $\cPGpl$ & $p$-val & $\cLRT$ & $p$-val
    \\
    \hline\hline
    MINOS vs NOvA & NO & 3.49 & 0.175 & 3.63 & 0.191 & 3.49 & 0.175
    \\
    & IO & 6.18 & 0.046 & 8.34 & 0.018 & 6.42 & 0.040
    \\
    \hline
    MINOS vs T2K  & NO & 5.23 & 0.073 & 5.23 & 0.083 & 5.22 & 0.074
    \\
    & IO & 8.27 & 0.016 & 8.79 & 0.014 & 8.30 & 0.016
    \\
    \hline
    NOvA vs T2K   & NO & 7.46 & 0.024 & 7.58 & 0.027 & 7.42 & 0.024
    \\
    & IO & 0.19 & 0.893 & 1.15 & 0.660 & 0.27 & 0.875
    \\
    \hline
  \end{tabular}
  \caption{PG analysis for pairwise compatibility of the accelerator
    experiments MINOS, NOvA, T2K within a given mass ordering under
    the prior constraint from reactor experiments on $|\Dmq_{3\ell}|$,
    using the three prior-constrained PG tests
    from~\cite{Coloma:2026cyb}.  For each test we give the value of
    the test statistic and the $p$-value and we fix $\sin^2\theta_{13}
    = 0.0225$ as well as the ``12'' parameters in the analysis.}
  \label{tab:PG_acc_app}
\end{table}

In Tab.~\ref{tab:PG_acc_app} we provide the results of the pairwise
accelerator experiment consistency for all three test statistics,
complementing the \PGpl\ analysis shown in Tab.~\ref{tab:PG_acc}.  In
this analysis, we have the two parameters $\theta_{23}$ and $\dCP$
unconstrained by the ``prior'', and one prior-constrained parameter
$|\Dmq_{3\ell}|$, corresponding to the case $p=2$ and $q=1$.  The
$p$-values for the PG$^*$ and PG$^+$ tests are calculated with the
routine provided by~\cite{Coloma:2026cyb}.  Numerically they turn out
to be close to the ones from a $\chi^2$-distribution with 2 degrees of
freedom, as it applies for the \LRT\ test as well as the standard PG
for 2 parameters.  As discussed in~\cite{Coloma:2026cyb}, in the limit
of ``strong prior'', all three test statistics converge to the
standard PG test of $A$ versus $B$ for the $p$ parameters
unconstrained by the prior, and therefore approach a $\chi^2$
distribution.  Hence, the similarity of the three tests shown in
Tab.~\ref{tab:PG_acc_app} suggests that this case is indeed close to
the ``strong prior'' limit.

\subsection{Global fit consistency analysis}
\label{sec:PGglobal}

In this subsection we provide a closer look at the consistency of the
various data sets with the global fit results for our two analysis
versions, w ATM-IC23 and w ATM-tables.  Let us write the combined
$\chi^2$ at the best fit point for a fixed MO = NO, IO as
\begin{align}
  \chi^2_\text{glob,MO} &= \sum_S \chi^2_S(\widehat{\bm{\theta}}_\text{MO})
  = \sum_S \left[ \Delta\chi^2_S(\widehat{\bm{\theta}}_\text{MO}) + \Delta\chi^2_{S,\text{MO}}
    + \chi^2_{S,\text{min}} \right] \,,
\end{align}
where $S$ runs over the considered data sets,
$\widehat{\bm{\theta}}_\text{MO}$ denotes the best fit parameters of
the global fit for the ordering MO and
\begin{align}
  \Delta\chi^2_S(\widehat{\bm{\theta}}_\text{MO}) &= \chi^2_S(\widehat{\bm{\theta}}_\text{MO})
  - \chi^2_{S,\text{min,MO}}  \equiv \delta^\text{par}_{S,\text{MO}}\,,  \label{eq:delta_par}\\
  \Delta\chi^2_{S,\text{MO}} &=
  \chi^2_{S,\text{min,MO}}  - \chi^2_{S,\text{min}} \equiv \delta^\text{ord}_{S,\text{MO}}  \,, \label{eq:delta_ord} \\
  \Delta_{S,\text{MO}} & \equiv \delta^\text{par}_{S,\text{MO}} + \delta^\text{ord}_{S,\text{MO}} \,, \label{eq:DeltaS}
\end{align}
where $\chi^2_{S,\text{min,MO}}$ is the minimum of the $\chi^2$ of
data set $S$ for fixed mass ordering MO, and $\chi^2_{S,\text{min}}$
is the minimum also with respect to the MO.  As a straightforward
generalization of the PG statistic from Eq.~\eqref{eq:PG1} we obtain
for the PG for fixed MO
\begin{align}\label{eq:PGglob}
  \chi^2_\text{PG,MO}
  = \sum_S \delta^\text{par}_{S,\text{MO}} =
  \sum_S \left[ \chi^2_S(\widehat{\bm{\theta}}_\text{MO}) - \chi^2_{S,\text{min,MO}} \right] \,.
\end{align}
The quantities $\Delta_{S,\text{MO}}, \delta^\text{par}_{S,\text{MO}},
\delta^\text{ord}_{S,\text{MO}}$ have a clear interpretation:
$\delta^\text{par}_{S,\text{MO}}$ is the ``cost'' in $\chi^2$ for the
data set $S$ to accommodate the parameters at the global best fit
point, and is therefore a measure of the consistency of the data set
$S$ with the global fit within a fixed MO, whereas
$\delta^\text{ord}_{S,\text{MO}}$ emerges from the intrinsic MO
preference of the set $S$, indicating the cost of forcing the MO to a
specific case (with $\delta^\text{ord}_{S,\text{MO}} = 0$ if $S$
prefers the MO under consideration), and $\Delta_{S,\text{MO}}$
corresponds to the total ``cost'' for the data set $S$ to accommodate
the global best fit in the ordering MO.  The values of
$\delta^\text{par}_{S,\text{MO}}, \delta^\text{ord}_{S,\text{MO}}$ and
$\chi^2_\text{PG,MO}$ depend on (i) how the global data is divided
into subsets $S$, and (ii) which parameters are minimized in
$\chi^2_{S,\text{min}}$.  Note that
\begin{equation}\label{eq:diffs}
  \Delta\chi^2_{S,\IOmNO} = \Delta_{S,\text{IO}} - \Delta_{S,\text{NO}} \,,
\end{equation}
with $\Delta\chi^2_{S,\IOmNO}$ defined in Eq.~\eqref{eq:defD_S},
which is however independent of which parameters are minimized.

\begin{table}[t]\centering
  \begin{tabular}{|llc|}
    \hline
    Data set & minimized parameters & \# dof\\
    \hline
    atmospheric, accelerator & $|\Dmq_{3\ell}|, \theta_{23},\dCP$ & 3 \\
    MBL reactor & $|\Dmq_{3\ell}|$ & 1 \\
    LBL reactor and solar & $\Dmq_{21}, \theta_{12}$ & 2 \\
    JUNO & $|\Dmq_{3\ell}|, \Dmq_{21}, \theta_{12}$ & 3 \\
    \hline
  \end{tabular}
  \caption{Minimized parameters for the various data sets.}
  \label{tab:par_min}
\end{table}

Below we present an analysis where we adopt the following choice to
calculate $\chi^2_{S,\text{min}}$.  In Tab.~\ref{tab:par_min} we show
which parameters are minimized for the different classes of
experiments.  They include the ``relevant'' parameters for each set of
experiments.  Note, however, that for all cases we keep $\theta_{13}$
fixed at the global best fit point.  Hence the analysis is not
sensitive to possible tensions related to this parameter, for instance
between MBL reactor and accelerator appearance data.  We have adopted
this choice to avoid that the fit of some data runs into unphysical
(or uninteresting) regions.

\begin{figure}[t]\centering
  \includegraphics[width=\textwidth]{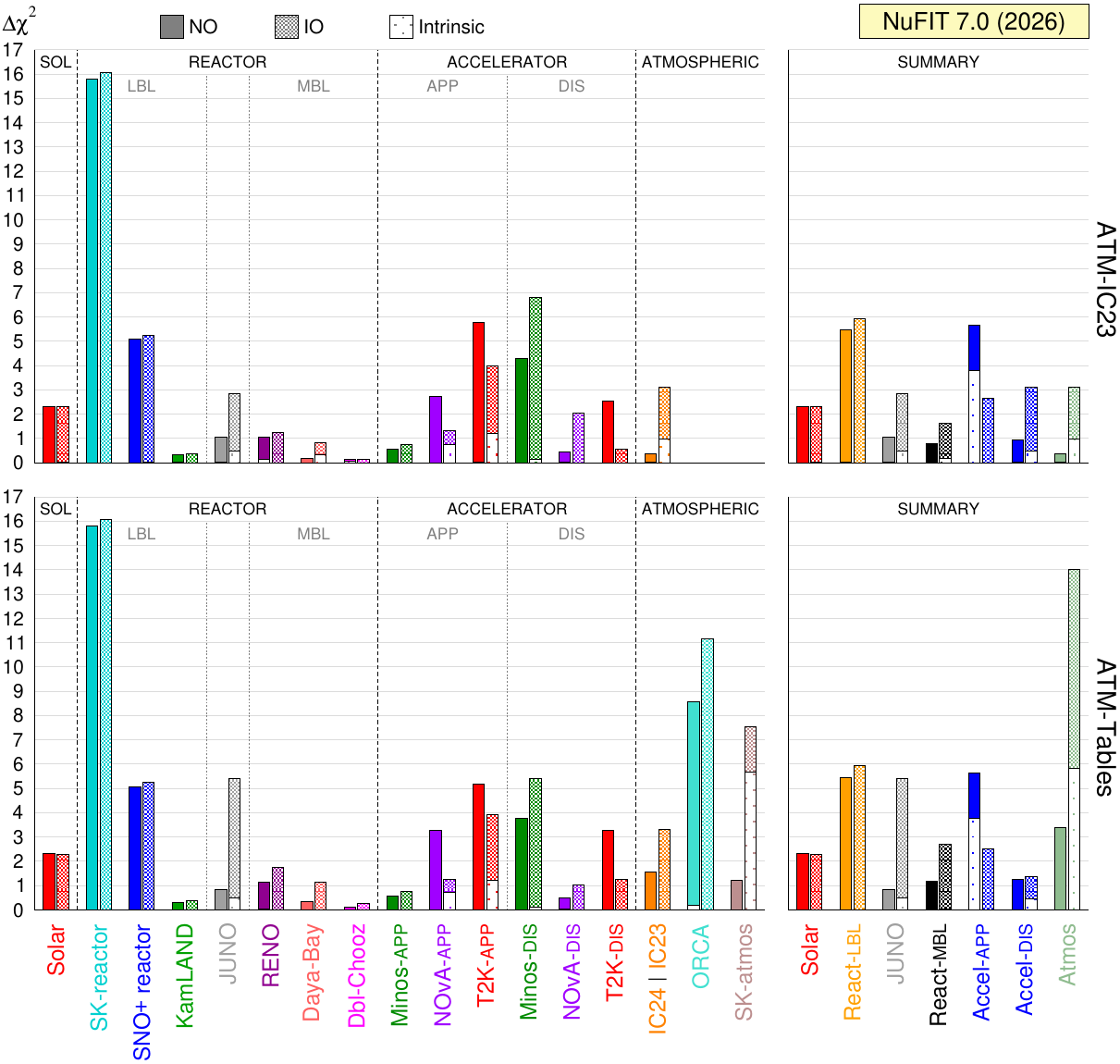}
  \caption{Tensions $\Delta_{S,\text{MO}}$ as defined in
    Eq.~\eqref{eq:DeltaS} of the individual experiments with respect
    to the global best fit point for NO (left bars) and IO (right
    bars); top panel for the global fit with ATM-IC23, bottom panel
    with ATM-tables.  The white-dotted parts of the bars indicate the
    intrinsic MO sensitivity, $\delta^\text{ord}_{S,\text{MO}}$
    defined in Eq.~\eqref{eq:delta_ord}.  In the right part of the
    figures, some experiments are grouped into classes according to
    the labels; bars for solar and JUNO are the same in the left and
    right parts and reproduced for clarity.}
  \label{fig:histo}
\end{figure}

The bar diagram in Fig.~\ref{fig:histo} shows the
$\Delta_{S,\text{NO}}$ and $\Delta_{S,\text{IO}}$ for our two global
fit variants.  The differences of the IO and NO bars correspond to the
bars shown in Fig.~\ref{fig:histo-diff}, see Eq.~\eqref{eq:diffs},
indicating the contribution to the MO discrimination, as discussed in
Sec.~\ref{sec:mo}.  The length of the bars shown in
Fig.~\ref{fig:histo} indicates a possible tension of the set with the
global fit, where we display also the contribution of the intrinsic MO
discrimination $\delta^\text{ord}_{S,\text{MO}}$ as the white-dotted
part of the bars.  While a precise statistical interpretation of the
bar-lengths is difficult, a rule of thumb is that
$\Delta_{S,\text{MO}}$ should follow approximately a $\chi^2$
distribution with the number of degrees of freedom given by the
minimized parameters as shown in Tab.~\ref{tab:par_min} for each
set.\footnote{The approximation should hold when there are many sets
and the global best fit point is not dominated by a single set.}
Hence, a bar significantly longer than the number of parameters shown
in the table indicates tension.

We recognize the strong tension of SuperK reactor data in both
orderings, as well as somewhat less severe, the ORCA tension.  Other
minor tensions in the fit are consistent with the discussions in the
main text, \textit{e.g.}, accelerator appearance data in NO, MINOS
disappearance data (driven by the non-maximal mixing preference) or
SNO+ reactor data.  Clearly visible is also the significant intrinsic
preference for NO of SuperK atmospheric data.  In the right part of
the diagrams, LBL reactor, MB reactor, accelerator appearance and
disappearance and atmospheric data are combined into a joint data set
each.  We note that the tension between T2K and NOvA appearance data
for NO appears as intrinsic contribution in this combination.  The
SK-reactor tension appears significantly reduced in the LBL-reactor
combination, due to the joint analysis with KamLAND data.  A similar
effect is visible for the ORCA tension in NO, once combined with the
remaining atmospheric samples.

For completeness we provide here also the PG analysis based on
Eq.~\eqref{eq:PGglob}.  We consider two versions of this analysis,
either testing the detailed division of the global data as shown in
the left part of Fig.~\ref{fig:histo} or the more condensed data sets
shown in the summary section of Fig.~\ref{fig:histo}.  Depending on
these divisions the relevant parameter counting is different.  As
shown in~\cite{Maltoni:2003cu}, in the Gaussian approximation,
$\chi^2_\text{PG,MO}$ is distributed as a $\chi^2$ with the number of
degrees of freedom given by
\begin{equation}\label{eq:dof}
  \text{dof} = \sum_S p_S - p_\text{tot} \,,
\end{equation}
where $p_S$ is the relevant number of parameters for set $S$, which we
chose according to Tab.~\ref{tab:par_min}, and $p_\text{tot} = 6$ is
the total number of oscillation parameters.

\begin{table}[t]\centering
  \begin{tabular}{|lc|ccc|ccc|}
    \hline & & \multicolumn{3}{|c|}{PG (NO)} & \multicolumn{3}{|c|}{PG
      (IO)}
\\
Analysis & & $\chi^2_\text{PG}$ & $p$-val & \#$\sigma$ &
    $\chi^2_\text{PG}$ & $p$-val & \#$\sigma$
\\
\hline w ATM-IC23
    (detailed) & (29 dof) & 42.4 & 0.052 & 1.9 & 43.7 & 0.039 & 2.1
   
\\
ATM-IC23 (summary) & (11 dof) & 12.7 & 0.31 & 1.0 & 19.5 &
    0.053 & 1.9
\\
ATM-tables (detailed) & (35 dof) & 53.7 & 0.023 &
    2.3 & 59.9 & 0.0055 & 2.8
\\
ATM-tables (summary) & (11 dof) &
    19.8 & 0.048 & 2.0 & 26.0 & 0.0065 & 2.7
\\
\hline
  \end{tabular}
  \caption{Global fit PG consistency tests for the analysis with
    ATM-IC23 and with ATM-tables.  We test the joint consistency of
    all data sets entering the global fit for the ``detailed''
    division in data sets according to the left part of
    Fig.~\ref{fig:histo} as well as for the ``summary'' division,
    which groups experiments into the sets shown in the right part of
    Fig.~\ref{fig:histo}.  We give the number of degrees of freedom
    (dof) according to Eq.~\eqref{eq:dof}, the value of
    $\chi^2_\text{PG}$, the $p$-value and the corresponding number of
    standard deviations for NO and IO.}
  \label{tab:PGglob}
\end{table}

The results of the PG analysis are shown in Tab.~\ref{tab:PGglob}.  We
observe the following: ($i$) Consistently the PG is better in NO than
in IO.  For the analysis with ATM-IC23, $p$-values for IO are still
around 4\%--5\%, whereas for the one with ATM-tables they are around
0.6\%.  ($ii$) Comparing the ``detailed'' and ``summary'' versions,
there are two competing effects: grouping the experiments into joint
sets can reduce the effect of single experiment tensions
(\textit{e.g.}, SK-reactor or ORCA), while increasing the number of
sets $S$ can lead to the dilution of tensions, as outliers can be
hidden in a large number of sets.  By looking at the numbers from
Tab.~\ref{tab:PGglob} we see that the first effect seems to dominate
slightly, as $p$-values are consistently higher for the summary than
the detailed analyses.  ($iii$) In the detailed analyses, the
$p$-values for NO are only 5\% (2\%) for the fits with ATM-IC23 (with
ATM-tables), indicating also some minor amount of tension in the fit,
though certainly at a statistically acceptable level.  ($iv$) We note
that this analysis is based only on $\delta^\text{par}_{S,\text{MO}}$,
\textit{i.e.}, the parameter consistency \emph{within} a given mass
ordering.  Hence, these results do not reflect the intrinsic MO
sensitivity of the sets and therefore take into account only the
colored parts of the bars shown in Fig.~\ref{fig:histo}.  The reason
for the relation in Eq.~\eqref{eq:PGglob} is that only within a fixed
mass ordering the standard statistical properties of the PG statistics
are satisfied (corresponding asymptotically to a $\chi^2$
distribution).

\section{On the $T$ distribution for the accelerator--reactor synergy}
\label{sec:T_acc}

In this appendix we derive the result that the statistic $T =
\Delta\chi^2_\IOmNO$ for the accelerator--reactor disappearance
combination follows a normal distribution with the mean $T_0$ given in
Eq.~\eqref{eq:T0_acc_rea} and standard deviation $2\sqrt{T_0}$.

Let us consider disappearance measurements of $\Delta_{ee} \equiv
\Dmq_{ee}$ and $\Delta_{\mu\mu} \equiv \Dmq_{\mu\mu}$.  As shown in
Ref.~\cite{Nunokawa:2005nx}, they are given by
\begin{align}
  \begin{split}
    \Delta_{ee} &= \Delta_{31} - \sin^2\theta_{12} \Delta_{21} \,,
    \\ \Delta_{\mu\mu} &= \Delta_{31} +(\gamma - \cos^2\theta_{12})
    \Delta_{21} \,,
  \end{split}\label{eq:Dmq_eff}
\end{align}
with $\gamma = \sin\theta_{13} \sin 2\theta_{12} \tan\theta_{23}
\cos\dCP$ and $\Delta_{ij} \equiv \Dmq_{ij}$.  These expressions hold
for both orderings.  With $R = \cos2\theta_{12} - \gamma$ follows
Eq.~\eqref{eq:del_ee_mm}, \textit{i.e.}:
\begin{align}
  |\Delta_{ee}| - |\Delta_{\mu\mu}| = \pm R \Delta_{21} \,,
\end{align}
where the $+(-)$ sign applies for NO (IO).  Now we consider observed
values $\Delta_{ee}^\text{obs}$ and $\Delta_{\mu\mu}^\text{obs}$, with
uncertainties of $\sigma_{ee}$ and $\sigma_{\mu\mu}$, respectively.
The combined measurement for the parameter $\Dmq_{31}$ is described by
\begin{align}
  \chi^2(\Delta_{31}) = \frac{[\Delta_{31} - \sin^2\theta_{12}
      \Delta_{21} - \Delta_{ee}^\text{obs}]^2}{\sigma_{ee}^2} +
  \frac{[\Delta_{31} +(\gamma - \cos^2\theta_{12}) \Delta_{21} -
      \Delta_{\mu\mu}^\text{obs}]^2} {\sigma_{\mu\mu}^2} \,.
\end{align}
Minimization with respect to $\Delta_{31}$ gives
\begin{align}
  \chi^2_\text{min} = \frac{(|\Delta_{ee}^\text{obs}| -
    |\Delta_{\mu\mu}^\text{obs}| \mp R \Delta_{21} )^2} {\sigma_{ee}^2
    +\sigma_{\mu\mu}^2} \,.
\end{align}
The upper (lower) sign holds for NO (IO).  Using that by construction
$|\Delta_{\alpha\alpha}^\text{obs,NO}| =
|\Delta_{\alpha\alpha}^\text{obs,IO}|$, it follows that
\begin{align}\label{eq:T}
  T = \chi^2_\text{min,IO} - \chi^2_\text{min,NO} = \frac{4
    R\Delta_{21}(|\Delta_{ee}^\text{obs}|
    - |\Delta_{\mu\mu}^\text{obs}|)}{\sigma_{ee}^2 +\sigma_{\mu\mu}^2} \,.
\end{align}
In addition to the assumption $|\Delta_{\alpha\alpha}^\text{obs,NO}| =
|\Delta_{\alpha\alpha}^\text{obs,IO}|$, we have also assumed that the
$\sigma_{\alpha\alpha}$ are the same for both orderings.  For the
experiments considered in Sec.~\ref{sec:reaclbl}, both assumptions
hold to good accuracy.  In case of small differences of the
uncertainties we have symmetrized $\sigma_{\alpha\alpha}$ between the
orderings.

In the Gaussian approximation, we can write
\begin{align}
  \Delta_{\alpha\alpha}^\text{obs} =
  \Delta_{\alpha\alpha}^\text{true} + \epsilon_\alpha \sigma_{\alpha\alpha}
  \qquad (\alpha = e,\mu)\,,
\end{align}
where $\Delta_{\alpha\alpha}^\text{true}$ is understood as the
expressions in Eq.~\eqref{eq:Dmq_eff} evaluated at the (unknown) true
values of the oscillation parameters, and $\epsilon_\alpha$ are
independent standard-normal random variables, \textit{i.e.},
$\langle\epsilon_\alpha\rangle = 0$,
$\langle\epsilon_\alpha\epsilon_\beta\rangle = \delta_{\alpha\beta}$.
Inserting these into Eq.~\eqref{eq:T}, we obtain that $T$ is
normal-distributed with
\begin{align}
  T_0 \equiv \langle T \rangle = \pm \frac{4 (R\Delta_{21})^2}{\sigma_{ee}^2 +\sigma_{\mu\mu}^2} \,,
\end{align}
which proves Eq.~\eqref{eq:T0_acc_rea}, as well as $\text{var}(T) =
\langle (T - T_0)^2 \rangle = 4 |T_0|$, which is therefore an explicit
example of the general result for the $T$ statistic derived
in~\cite{Blennow:2013oma}.

\bibliographystyle{JHEPmod}
\bibliography{references}

\end{document}